\documentclass[12pt,english]{article}
\usepackage[dvipsnames]{xcolor}
\usepackage{amsfonts,amsmath,amssymb,babel,fullpage,setspace,tikz,amsthm,paralist,graphicx}
\usepackage{natbib}
\usepackage{tikz}
\usepackage{dsfont}
\usepackage[multiple]{footmisc}
\usetikzlibrary{positioning, calc}
\providecommand{\U}[1]{\protect\rule{.1in}{.1in}}
\newtheorem{corollary}{Corollary}
\newtheorem{definition}{Definition}
\newtheorem{lemma}{Lemma}

\newtheorem{theorem}{Theorem}
\newtheorem{proposition}{Proposition}
\usetikzlibrary{decorations}

\usepackage{amsfonts}
\usepackage{lipsum}

\usepackage{lmodern}
\usepackage{enumitem}
\usepackage{dsfont}
\usepackage{appendix}

\usepackage{fancyhdr}
\usepackage{hhline}
\usepackage[super]{nth}
\usepackage[nice]{nicefrac}

\usepackage{multibib}
\newcites{Appendix}{References for Online Appendix}%
\usepackage{hyperref}
\definecolor{Redish}{HTML}{890F0F}
\hypersetup{colorlinks=true,linkcolor=Redish,filecolor=Redish,urlcolor=Redish,citecolor=Redish,}
\newcommand{\RN}[1]{%
  \textup{\uppercase\expandafter{\romannumeral#1}}%
}

\begin{document}
\title{Mechanism Design Beyond Expected Utility: \\
Dynamic (In)Consistency and Full Surplus Extraction  \thanks{We would like to thank Pierpaolo Battigalli, Florian Brandl, Gregorio Curello, David Dillenberger, Francesc Dilm\'e, Aram Grigoryan, Faruk Gul, Jay Lu, Andy Kleiner, Navin Kartik, Botond K\"{o}szegi, Kota Saito, Eddie Schlee, Denis Shishkin, Mark Whitmeyer, Frank Yang, Kun Zhang, and participants at numerous
seminars and conferences for helpful discussions and comments.}}

\author{David S.\ Ahn%
\thanks{Olin Business School, Washington University in St. Louis, ahnd@wustl.edu.}
\and Mengxi Zhang%
\thanks{Department of Economics, University of Bonn, mzhang@uni-bonn.de.}
\and Mu Zhang%
\thanks{Department of Economics, University of Michigan, muzhang@umich.edu.}}
\date{First posted draft: April 2, 2025 \\ This version: \today}
\medskip
\maketitle

\begin{abstract}

We study mechanism design for selling an indivisible object to a buyer with non-expected-utility preferences under objective risk. The buyer’s risk preference exhibits constant risk aversion, while his information preference is largely unrestricted. We develop a novel revelation principle for sophisticated non-expected-utility agents and establish Myersonian-style links between the buyer's information rent and the allocation rule. We then show that, with unrestricted dynamic mechanisms, the seller can approximately implement any allocation probability rule, including non-monotone ones, and any division of the associated surplus, including full surplus extraction. Full surplus extraction is robust to broader classes of non-expected-utility preferences and to private information about risk and information preferences. By contrast, restrictions on the number of stages or the branching structure of allocation lotteries can substantially limit surplus extraction. %

\end{abstract}

\newpage

\section{Introduction}

The theory of optimal mechanism design stands as a celebrated achievement of economic theory. However, many of its canonical insights rely critically on the assumption that agents have expected-utility (EU) preferences. Despite extensive work documenting the descriptive limitations of expected utility, our understanding of general mechanism design for agents with non-EU preferences remains limited.

Incorporating non-EU agents is not a simple matter of plugging a different utility functional into existing mechanisms---it expands the scope of design. We focus on environments with objective risk. In such environments, a key difference between EU and non-EU mechanism design is the role of dynamic mechanisms. With EU agents, when private information is fixed at the outset, dynamic mechanisms offer no advantage over static ones. For non-EU agents, the process of risk resolution affects behavior and therefore becomes an important instrument for implementation. Gaps between static and dynamic mechanisms have been observed in specific models with \textit{dynamic inconsistency}.\footnote{For example, see \citet{heidhues2017naivete, Balzer2022,ostrizek2023screening}.} However, a general understanding of the problem is still missing. Why does the equivalence between static and dynamic mechanisms break down? Is dynamic inconsistency indispensable, or can dynamic mechanisms matter even for dynamically consistent non-EU agents? How should a designer optimally use a dynamic mechanism once the risk resolution process becomes a design variable? We address these questions in the current paper.

To our knowledge, this paper is the first to analyze the full mechanism design problem for a broad and economically significant class of non-EU preferences. We consider the monopolistic screening problem: a risk-neutral monopolist can sell an object to a non-EU buyer with a privately known valuation. For tractability, we mainly focus on preferences satisfying \textit{constant risk aversion (CRA)} introduced by \citet{Safra1998}, though we will explain how our main insights extend more broadly. This class includes many popular non-EU models with a linear utility index for wealth.\footnote{Even for EU agents, mechanism design with a nonlinear utility index is still not well-understood. Examples of CRA include rank-dependent preferences \citep{QUIGGIN1982323}, disappointment aversion \citep{gul1991}, and mean-dispersion utility \citep{blavatskyy2010}, and convex and coherent risk measures that are widely used in finance and insurance \citep{ruschendorf2013mathematical}. } While a linear utility index implies risk neutrality in EU settings, our non-EU framework accommodates agents with any degree of risk aversion.\footnote{As shown by \citet{hinnosaar2018impossibility}, a risk-loving agent, whether EU or non-EU, can effectively be turned into a money pump. For this reason, we restrict attention to the risk-averse case of CRA preferences.}

In the risk-neutral EU benchmark, the buyer's payoff-relevant outcome is fully summarized by the allocation probability and expected payment. With a non-EU buyer, this reduced description is no longer sufficient: incentives can depend on how allocation and transfer risks are bundled, and on how the resulting uncertainty is resolved over time. As Section~\ref{section_info} discusses, there is a fundamental tension in how a non-EU agent evaluates dynamically resolved risk: in general, the buyer must either be sensitive to the risk-resolution process, corresponding to nonreduction of compound lotteries, or exhibit dynamic inconsistency. In either case, the resolution of risk becomes payoff relevant and therefore provides the seller with an additional screening instrument.

One methodological innovation of the paper is to observe that, for a non-EU agent, the relevant outcome is a \textit{compound lottery} over allocation-payment pairs, not merely a reduced allocation probability and expected transfer.  A simple example illustrates the key forces. 

\vspace{-1em}

\paragraph{Example 1.} Consider a buyer whose private value is either $\frac12$ or $1$, with probabilities $\frac25$ and $\frac35$, respectively. If the buyer were risk neutral, an optimal mechanism would be a posted price of $\$1$, yielding expected revenue $\frac35$. Suppose instead that the buyer has a non-EU preference: for a binary lottery that pays $x>0$ with probability $p$ and $0$ otherwise, his utility is $g(p)x$, where $g$ is a probability distortion function. Let $g(p)=\frac{1}{2}p^2+\frac{1}{2}p$.

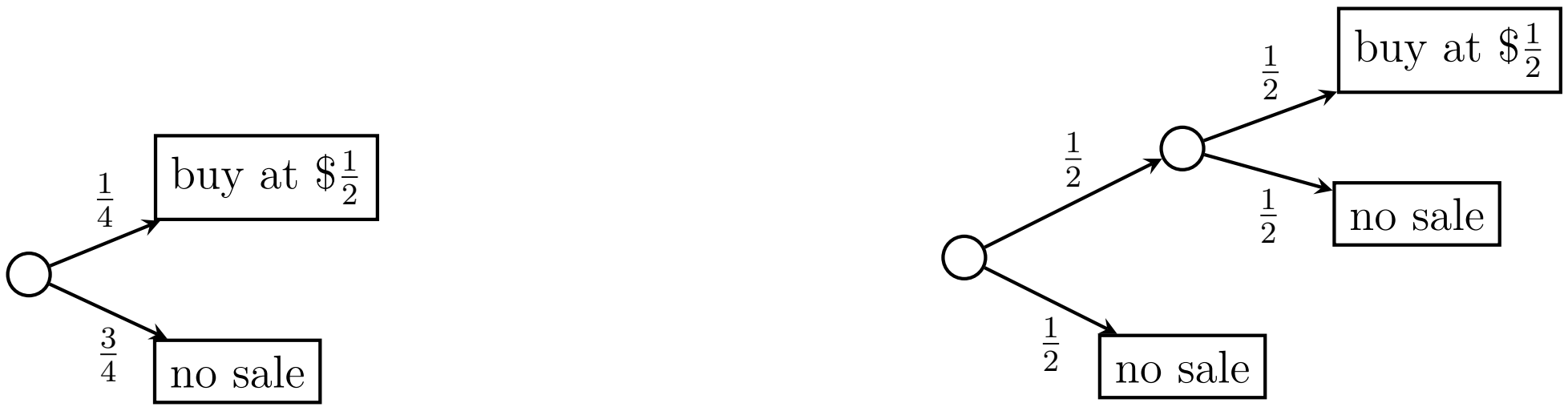
\begin{figure}[ht!]
\centering
\begin{minipage}[t]{0.45\textwidth}
\centering
\begin{tikzpicture}[>=stealth, thick, scale=0.8, every node/.style={scale=0.9}]
    \path[use as bounding box] (-1.8,-1.4) rectangle (2.8,2.4);

    \node (start_simple) [circle, draw] at (0,0) {};
    \node (win_simple) [rectangle, draw] at (2.45,1) {buy at $\$\frac{1}{2}$};
    \node (lose_simple) [rectangle, draw] at (2.15,-1) {no sale};

    \draw[->] (start_simple) -- (win_simple) node[midway, above] {$\frac{1}{4}$};
    \draw[->] (start_simple) -- (lose_simple) node[midway, below] {$\frac{3}{4}$};

\end{tikzpicture}

\bigskip
\small  Lottery $l$
\end{minipage}
\hfill
\begin{minipage}[t]{0.50\textwidth}
\centering
\begin{tikzpicture}[>=stealth, thick, scale=0.9, every node/.style={scale=0.9}]
    \path[use as bounding box] (-1.8,-1.4) rectangle (4.8,2.4);

    \node (start_combined) [circle, draw] at (0,0) {};
    \node (stage1_win) [circle, draw] at (2,1) {};
    \node (lose_combined) [rectangle, draw] at (2,-1) {no sale};
    \node (win_combined) [rectangle, draw] at (4.45,1.9) {buy at $\$\frac{1}{2}$};
    \node (lose_stage1) [rectangle, draw] at (4.15,0.4) {no sale};

    \draw[->] (start_combined) -- (stage1_win) node[midway, above] {$\frac{1}{2}$};
    \draw[->] (start_combined) -- (lose_combined) node[midway, below] {$\frac{1}{2}$};
    \draw[->] (stage1_win) -- (win_combined) node[midway, above] {$\frac{1}{2}$};
    \draw[->] (stage1_win) -- (lose_stage1) node[midway, below] {$\frac{1}{2}$};
\end{tikzpicture}

\bigskip
\small Compound lottery $l^2$
\end{minipage}
\caption{Compound lottery $l^2$ reduces to lottery $l$, but can generate more revenue.}
\label{fig:intro-example}
\end{figure}

The seller can do better by offering the low type a lottery $l$ that gives a $\frac{1}{4}$ chance of buying at price $\$\frac{1}{2}$ and a $\frac{3}{4}$ chance of no sale. The high type's value of mimicking the low type is $g(\frac{1}{4})[\frac{1}{2}]=\frac{5}{64}$. Thus, the seller can sell deterministically to the high type at price $\$\frac{59}{64}$ while keeping him truthful, assuming ties are broken in favor of the seller. Expected revenue is therefore $\$\frac{193}{320}>\$\frac35$. This lottery is illustrated in the left panel of Figure~\ref{fig:intro-example}.

The seller can do even better with a compound lottery $l^2$, as illustrated in the right panel of Figure~\ref{fig:intro-example}. Although $l^2$ reduces to $l$, its value depends on how the buyer evaluates compound lotteries. Suppose that he evaluates $l^2$ recursively. Conditional on the upper branch, the high type values the continuation lottery at $g(\frac{1}{2})[\frac{1}{2}]=\frac{3}{16}$, while his evaluation conditional on the lower branch is $0$.  Applying the same non-EU evaluation across the first-stage risk gives $g(\frac{1}{2})[\frac{3}{16}]=\frac{9}{128}$, which is lower than the high type's value of $l$. The seller can offer $l^2$ to the low type and charge the high type  $\$\frac{119}{128}>\$\frac{59}{64}$, raising expected revenue to $\$\frac{389}{640}$.

\medskip

The example demonstrates how compound lotteries expand incentive possibilities with non-EU agents. We make two observations, both of which will recur in stronger form in our results. First, single-stage randomization raises revenue, and two-stage compound lotteries raise it further. With sufficiently deep compound lotteries, revenue can approach full surplus. Second, the scheme improves efficiency by serving some low types. In fact, we show that revenue maximization leads to almost fully efficient trade.

The buyer in the above example evaluates $l^2$ using \textit{recursive utility} (RU), one possible \textit{information preference}: a way of evaluating risks resolved over time, or equivalently, compound lotteries. RU evaluates compound lotteries recursively and therefore remains dynamically consistent, while still allowing a preference over one-shot versus gradual resolution of uncertainty. Many other information preferences are possible. Once EU is relaxed, the buyer's attitude toward single-stage risk no longer uniquely determines how he evaluates risks that unfold gradually. Different information preferences can be consistent with the same \textit{static} risk preference but generate different incentive constraints in the designer's problem. An important alternative is the \textit{multi-self} model, in which the buyer reduces compound lotteries to their single-stage equivalents, generally inducing dynamic inconsistency across stages that can be exploited by the seller.

To fully understand the value of dynamic design, we study the seller's problem across \textit{all} information preferences that share the same risk preference. The sensitivity of mechanism design to information preferences may seem to intractably complicate the problem, since a complete analysis would have to cover many possible ways of evaluating compound lotteries. We address this by first analyzing an important benchmark information preference—recursive utility—and then showing how the RU analysis extends to general information preferences.

RU is special among information preferences because it is dynamically consistent. It allows us to focus on mechanisms that solicit a single type report. This simplification permits a complete characterization
of implementable (i.e., incentive-compatible) mechanisms. For any compound allocation rule, we identify lower and upper bounds on payoff differences, or information rents, across types, effectively providing a generalization of Myerson's envelope condition. This is where the CRA assumption does most of the work: as in the EU case, the envelope characterization relies on the linearity of the  utility index in monetary payoffs.  Importantly, any implementable allocation-payoff pair can be implemented by a full-insurance mechanism: truthful reporting gives each type a constant payoff across all realizations of the allocation lottery, while  misreporting  exposes him to payoff risk.

We then use these bounds to study surplus extraction under
the additional requirement of stage-wise individual rationality. We show that by spreading the resolution of allocation risk over sufficiently many stages, the seller can approximately implement any allocation probability rule, including non-monotone ones, and any division of the resulting surplus. In particular, she can extract arbitrarily close to the entire surplus.

The benchmark RU model turns out to be essential in understanding implementation across all information preferences. We show that the payoff bounds derived under RU suffice for implementation under any information preference with the same risk preference. In this sense, RU is the most challenging information preference for the designer. The key to this generalization is that any payoff of the buyer that is implementable under RU can be replicated by a mechanism in which the buyer with an arbitrary information preference acts, for incentive purposes, \textit{as if} he had RU. The actual information preference therefore becomes irrelevant. This yields full surplus extraction for all information preferences sharing the same risk preference, without even requiring the designer to know the buyer's information preference. This generality is economically important because it shows that full surplus extraction is not an artifact of a particular model of compound-lottery evaluation. It arises from the fundamental tension in how non-EU agents evaluate dynamically resolved risk. In particular, it does not rely on dynamic inconsistency: even dynamically consistent RU buyers can be maximally exploited.

With a risk-neutral EU buyer, a monopolist maximizes revenue with a posted price that leaves high-value types with information rents and inefficiently excludes some low-value types. Our result sharply departs from both features: the seller can make information rents and allocative inefficiencies arbitrarily small. We do not, however, interpret this result literally as an empirical prediction, but rather in the same spirit as the celebrated full-surplus-extraction result of \citet{Cremer1988} with correlated values among bidders. That result importantly reveals the power of unrestricted mechanism design with correlated values, while also posing the challenge of reconciling its stark implications with the Myerson benchmark under independent values.  The key feature of the Cr\'{e}mer--McLean mechanism is its reliance on unbounded transfers: with a fixed bound on transfers, revenue
approaches the independent-values benchmark as correlation vanishes. Similarly, our results reveal the remarkable power of dynamic mechanisms for screening non-EU agents. To understand how much of this potential can be realized in practice, we need to identify which features of our mechanisms  are essential for full surplus extraction. The tractability of our framework, particularly the
connection we establish between the buyer's information
rent and the compound allocation rule,  is crucial for this diagnosis.

To understand the limits of surplus extraction, we test the robustness of our results in two directions: relaxing preference assumptions and restricting mechanisms. Full surplus extraction turns out to be remarkably robust along the first direction. We show that it survives when the buyer has private information about his risk preference, his information preference, or both. In fact, the buyer need not have a fixed risk preference across stages, nor even have well-defined
preferences over dynamically resolved risk. We also show that full surplus extraction does not rely on the linear utility index in our baseline CRA model.
It extends to the broader class of biseparable preferences with
strict probability distortion. These preferences separate probability weighting from outcome utility in the evaluation of binary lotteries while allowing the latter to have arbitrary curvature.

These robustness results naturally turn our attention to the second direction. Even if a preference model accurately describes the buyer's behavior in simple settings, a designer may be unwilling to rely on sophisticated behavior in increasingly complex mechanisms. 
Motivated by this concern, we examine the performance of mechanisms with restrictions on their depth or on the branching structure of allocation lotteries.\footnote{The precise preference assumptions underlying each result are specified in Section~\ref{sect:extension}.} This approach allows us to assess the revenue consequences of these restrictions without imposing assumptions on how buyers behave in more complex mechanisms. Regarding depth, we show that with a fixed upper bound on the number of stages, maximal revenue approaches the risk-neutral benchmark as preferences approach risk neutrality. Regarding branching structure, we study a class of mechanisms where the only uncertainty in each stage is whether the mechanism terminates or continues. This class rules out full surplus extraction even with arbitrarily many stages. These results highlight the importance
of unrestricted uncertainty resolution, which in our model plays a role analogous to that of unbounded transfers in the Cr\'{e}mer--McLean mechanism.

In non-EU mechanism design, one might naturally expect
the central modeling challenge to be specifying buyers'
preferences. Taken together, however, our results suggest that understanding buyers' responses to mechanism complexity may be even more important for assessing the limits of surplus extraction. A key question is how features of mechanisms,
such as the depth and structure of uncertainty resolution,
affect buyer behavior. Our tractable framework provides
a useful foundation for further research in this direction.

\medskip

\noindent \textbf{Related Literature.} Our paper contributes to the understanding of mechanism design with non-EU preferences. Earlier work compared the performance of specific auction formats \citep[e.g.,][]{neilson1994, che2006} and documented departures from the EU revenue-equivalence benchmark. More closely related to our paper, \citet{Gershkov2022} characterize optimal \textit{static} auctions for agents with CRA preferences. Notably, these mechanisms still leave agents with strictly positive information rents. Our focus is instead on the power of dynamic mechanisms: in particular, we show that they allow the seller to extract almost the full surplus.

As noted earlier, similar gaps between static and dynamic mechanisms for non-EU agents have been documented in settings with dynamic inconsistency arising from present bias \citep{HeidhuesKoszegi2010,heidhues2017naivete}, expectations-based reference dependence \citep{HeidhuesKoszegi2014,Balzer2022}, or frame-dependent preferences \citep{ostrizek2023screening}. These papers fix a specific behavioral model and show that dynamic mechanisms for monopolistic screening can extract more surplus than static mechanisms, even while inducing the same physical allocation. Here, we investigate the power of dynamic mechanisms in full generality, across broad classes of both non-EU risk preferences and information preferences. This clarifies the magnitude of the revenue gains from dynamic mechanisms, the robustness of those gains, and the features of mechanisms that enable them.

Most closely related to our work is the subsequent paper by
\citet{RiveraStrack2025}. They develop a geometric approach to dynamic implementation with sophisticated non-EU agents who reduce
compound lotteries to their single-stage equivalents.  Our analysis differs along three
dimensions. First, whereas
they focus on exploiting the dynamic inconsistency of multi-self preferences, we allow for general, and even unknown, information preferences. In particular, our results for recursive utility establish that full surplus extraction does not rely on dynamic inconsistency. Second, the two papers consider distinct classes of risk preferences. \citet{RiveraStrack2025} identify uniform
non-quasi-concavity (NQC), a property capturing aversion
to mixtures of indifferent lotteries, as a key condition for full
surplus extraction. Our baseline analysis focuses on
CRA preferences, whose structure permits Myersonian characterizations of implementability and explicit constructions of the corresponding mechanisms. Our full-surplus-extraction result extends to the broader class of biseparable preferences. The key
force we identify is probability distortion over binary risk. The biseparable
and NQC classes overlap, but neither contains the other. Third, while we focus on monopolistic screening,
\citet{RiveraStrack2025} study a broader range of economic
environments, including settings with multiple agents and
settings without monetary transfers. Their findings thus
further demonstrate the robustness of the economic insights
from our analysis beyond the particular setting studied here. %

More broadly, a growing literature studies surplus extraction with ambiguity-averse agents, including \citet{BOSE20092084} and \citet{AusterKellner2022}. In these papers, dynamic mechanisms extract additional surplus because agents hold multiple beliefs about other agents' types; this logic does not apply to our single-agent environment. A separate strand allows the designer to introduce ambiguity directly into the mechanism, as in \citet{bose2014mechanism}, \citet{ditillio2017}, and \citet{guo2019mechanism}. These results rely on inducing subjective ambiguity in the mechanism, whereas our construction exploits the manner in which objective uncertainty is resolved.

Another large literature studies mechanism design and auctions with risk-averse EU bidders \citep[e.g.,][]{matthews1983selling,Maskin1984,baisa2017auction}. A key difference is that, under EU, dynamic mechanisms offer no special advantage over static ones. Our focus is precisely on the additional surplus that dynamic mechanisms can extract when EU is relaxed. This contrast highlights why insights and methods from EU risk aversion do not directly transfer to non-EU environments.

Finally, more distantly related is recent work by \citet{DS2021,DS2025} on matching problems with non-EU agents. %
Although the applications and techniques are quite different, a common theme is that the welfare implications of mechanisms with non-EU agents diverge sharply from the EU benchmark.

The remainder of the paper is organized as follows. Section~\ref{section_model} formally introduces the model. Section~\ref{section_mechanism} considers the general implementation problem and proposes an appropriate revelation principle. Section~\ref{section_imp} characterizes the set of implementable mechanisms. Section~\ref{sect_full} proves full surplus extraction and constructs the implementing mechanism. Section~\ref{sect:extension} studies the robustness of our results. Appendix~\ref{appendix_CRA} provides a detailed discussion of CRA preferences, with concrete examples contained in \hyperref[OA_examples]{Online Appendix~\RN{1}}. Appendix~\ref{appendix_proof} proves our main results. Additional results and proofs are provided in
\hyperref[OA_proofs]{Online Appendix~\RN{2}}.

\section{The Model}\label{section_model}
A risk-neutral seller (she) owns an indivisible object, with her value normalized to zero. A buyer (he) has a privately known type $\theta \in \Theta = [0, 1]$ reflecting his monetary valuation for the object, drawn from a commonly known distribution $F$ with strictly positive density $f$ over $\Theta$. We focus on a single buyer to isolate the role of dynamic randomization.

Some notation is required to describe the buyer's preference. For any compact metric space $X$, let $\mathcal{L}(X)$ denote the set of Borel probability measures on $X$, endowed with the topology of weak convergence. We refer to these measures as \textit{(single-stage) lotteries}. Define $\mathcal{L}^0(X) \equiv X$ and $\mathcal{L}^1(X) \equiv \mathcal{L}(X)$, and inductively set $\mathcal{L}^K(X) = \mathcal{L}(\mathcal{L}^{K-1}(X))$ for integers $K \geq 2$. 
We refer to elements of $\mathcal{L}^K(X)$ as \textit{$K$-stage lotteries}. Let $\Gamma(X) = \bigcup_{K=0}^{\infty} \mathcal{L}^K(X)$ denote the collection of compound lotteries of arbitrary finite depth.\footnote{We identify $\mathcal{L}^K(X)$ with its embedding in $\mathcal{L}^{K+1}(X)$ obtained by adding a degenerate final stage.} We will use $x$, $l$, $l^K$, and $\gamma$ to denote generic elements of $X$, $\mathcal{L}(X)$, $\mathcal{L}^K(X)$, and $\Gamma(X)$, respectively.  For each 
$\gamma\in \Gamma(X)$, let $\overline{\gamma}$ be the single-stage lottery that induces the same distribution over $X$ as $\gamma$. 

Further, let $\Delta(X)\subseteq \mathcal{L}(X)$ denote the set of single-stage lotteries with finite support, which we call \textit{simple single-stage lotteries}. Likewise, for $K\geq 2$, let $\Delta^K(X)=\Delta(\mathcal{L}^{K-1}(X))\subseteq \mathcal{L}^K(X)$ denote the set of $K$-stage lotteries whose first-stage support is finite. Any $l^K\in \Delta^K(X)$ can be represented as $(l_j^{K-1},p_j)_{j=1}^M$, assigning probability $p_j$ to the $(K-1)$-stage lottery $l_j^{K-1}\in \mathcal{L}^{K-1}(X)$. Finally, let $\delta_x$ denote the degenerate lottery that assigns probability one to outcome $x\in X$.

Two instances of $X$ are relevant for our analysis. First, a deterministic \emph{outcome} in our environment is an allocation-transfer pair $s=(\alpha,\tau)$, where $\alpha\in\{0,1\}$ indicates whether the buyer receives the object and $\tau\in[-\bar{\tau},\bar{\tau}]$ is the monetary transfer from the buyer to the seller.\footnote{The transfer bounds ensure that the buyer's utility is well defined and bounded from below. They can be chosen arbitrarily large and therefore impose no economically meaningful restriction. For our main results to hold, it suffices to have $\bar{\tau}\geq 1$.} The outcome space is $S=\{0,1\}\times[-\bar{\tau},\bar{\tau}]$.  In Section~\ref{section_mechanism}, we work with compound lotteries over outcomes to define mechanisms and social choice functions.

Second, a type-$\theta$ buyer evaluates a deterministic outcome $s=(\alpha,\tau)\in S$ through the \emph{monetary payoff} $z=\theta\alpha-\tau$. Since $\theta\in[0,1]$ and transfers are bounded, $z$ lies in the monetary-payoff space $Z\equiv[-\bar{\tau},\,1+\bar{\tau}]$. Each compound lottery over outcomes $\gamma\in\Gamma(S)$ induces, for type $\theta$, a compound lottery over  monetary payoffs, denoted by $\gamma_\theta\in\Gamma(Z)$. We define $l_\theta$ and $l^K_\theta$ analogously for $l\in\mathcal L(S)$ and $l^K\in\mathcal L^K(S)$. 

Throughout, we assume that the buyer’s preference satisfies \emph{law invariance}: his evaluation depends only on the induced compound lottery over monetary payoffs, not on the randomization device or the compound outcome lottery that generates it. Accordingly, in the rest of this section we restrict attention to $\Gamma(Z)$ when describing the buyer’s preference.%

\subsection{Risk Preference}\label{sect:risk}
We first describe the buyer's \emph{risk preference}, i.e., his preference over single-stage lotteries $\mathcal{L}(Z)$. We assume that this preference admits a continuous utility representation, $U:\mathcal{L}(Z)\to\mathbb{R}$, that is strictly monotone with respect to first-order stochastic dominance.  We maintain these properties when extending the analysis to more general non-EU preferences in Section~\ref{sect:generalpreference}.
 By law invariance, type $\theta$'s utility for an outcome lottery $l\in\mathcal{L}(S)$ is $U(l_\theta)$.

In the baseline model, we focus on the risk-averse case
of CRA preferences introduced by \citet{Safra1998}. We say that $U$ exhibits \emph{risk-averse CRA} if it satisfies three properties, formalized in Appendix~\ref{appendix_CRA}. The first two are affine-invariance properties, which we summarize as follows. For a payoff lottery $l$ and constants $a>0$ and $b\in\mathbb R$, let $A_{a,b}(l)$ denote the distribution of $az+b$, where $z$ is distributed according to $l$, whenever the resulting lottery is supported on $Z$. Then
\[
U(A_{a,b}(l))=aU(l)+b,
\]
capturing the analogues of constant absolute risk aversion  and constant relative risk aversion. The third property is a preference for hedging across equally favorable payoff positions, which implies the standard notion of risk aversion as aversion to mean-preserving spreads \citep[Proposition~2]{dekel1989}.

Under the maintained assumptions of continuity and monotonicity, the three properties above are equivalent to the following representation: there exists a compact set $\Phi$ of strictly increasing, convex, and onto functions $\phi:[0,1]\to[0,1]$ such that, for every payoff lottery $l\in\mathcal L(Z)$ with cumulative distribution function $F_l$,
\begin{equation}\label{eq_CRA}
    U(l)=-\bar{\tau}+\min_{\phi\in\Phi}\int_{-\bar{\tau}}^{1+\bar{\tau}}\phi\bigl(1-F_l(t)\bigr)\,dt.
\end{equation}

Under expected utility, risk aversion is captured by the curvature of the utility index over monetary payoffs. By contrast, under risk-averse CRA preferences, the utility index is linear and risk aversion is generated entirely by probability distortions. Specifically, the buyer considers
a family of convex distortions of objective probabilities and adopts the least favorable evaluation. This class encompasses risk-averse versions of several widely used non-EU specifications with linear utility indices, including rank-dependent utility \citep{QUIGGIN1982323}---which, with a linear utility index, reduces to dual utility \citep{yaari1987}---disappointment aversion \citep{gul1991}, mean-dispersion preferences \citep{rockafellar2006,blavatskyy2010}, and coherent risk measures widely used in insurance and finance  \citep{ruschendorf2013mathematical}. Appendix \ref{appendix_CRA} and \hyperref[OA_examples]{Online Appendix~\RN{1}} provide a detailed discussion of CRA preferences and these examples.

The buyer's evaluation of binary lotteries plays an important role in our analysis. Define $g(p)\equiv U\bigl((1,p;0,1-p)\bigr)$ for all $p\in[0,1]$.
Under the representation (\ref{eq_CRA}), we have $g(p)=\min_{\phi\in\Phi}\phi(p)$. In addition, for any binary lottery $(c,p;d,1-p)$ with $c\ge d$, we have $U\bigl((c,p;d,1-p)\bigr)=g(p)c + (1-g(p))d$. %
 While each $\phi$ is convex, $g$ is not necessarily convex.  However, since each $\phi$ is convex and onto, it satisfies $\phi(p)\leq p$ for all $p\in[0,1]$, hence $g(p)\leq p$. This reflects the buyer's overweighting of the worse payoff and underweighting of the better payoff.

\subsection{Information Preferences}\label{section_info}
We now describe the buyer's preference $\succsim$ by extending his risk preference over single-stage lotteries $\mathcal{L}(Z)$ to all compound lotteries $\Gamma(Z)$. Under EU, the buyer is indifferent between any compound lottery and its reduced single-stage lottery, so his risk preference uniquely determines $\succsim$.  Once EU is relaxed, however, multiple information preferences are compatible
with the same risk preference.
 
We assume that $\succsim$ is represented by a utility function $\mathcal{U}:\Gamma(Z)\to\mathbb{R}$.
For any $K\geq 1$, law invariance implies that a type-$\theta$ buyer evaluates an outcome compound lottery $l^K\in\mathcal{L}^K(S)$  by $\mathcal{U}(l^K_\theta)$. We say $\mathcal{U}$ \emph{extends} $U$ if $\mathcal{U}(l) = U(l)$ for all $l\in \mathcal{L}(Z)$. While $\mathcal U$ agrees with $U$ on single-stage
lotteries, its evaluation of compound lotteries
may depend on how uncertainty is resolved across
stages, including the depth and
structure of the compound lottery. %
We maintain the assumption that $\mathcal{U}(\gamma)\leq \mathbb{E}(\overline\gamma)$ for all $\gamma\in \Gamma(Z)$ so that introducing compound risk does not overturn the buyer's risk aversion.

The only additional restriction on $\mathcal U$ is consequentialism: at any decision node, the buyer's evaluation of a continuation problem depends only on the continuation compound lottery induced from that node onward, and not on unrealized branches or on the path by which the node was reached. Under consequentialism, \citet{Karni1991} show that the independence axiom of expected utility  is equivalent to the conjunction of two axioms: Dynamic Consistency (DC) and Reduction of Compound Lotteries (ROCL).\footnote{We thank Eddie Schlee for pointing us to this paper; it sparked the initial idea for this project.} Intuitively, DC requires preferences over compound lotteries to be consistent across stages: if two $K$-stage lotteries differ only in the $(K-1)$-stage continuation lottery assigned to a single branch, then the ranking of the two $K$-stage lotteries must coincide with the ranking of those two continuation lotteries when compared directly. ROCL, in turn, requires indifference between any two compound lotteries that induce the same single-stage lottery. Accommodating non-EU preferences over compound lotteries therefore requires relaxing ROCL, DC, or both.

Since the buyer may be dynamically inconsistent, we must explicitly specify his choice behavior in a dynamic mechanism. A naive dynamically inconsistent buyer can be exploited via a ``money pump'' (e.g., \citealt{green1987making}). We therefore focus on the nontrivial case of a fully sophisticated buyer, who recognizes his dynamic inconsistency and strategically anticipates his future decisions when making current choices.  
In this framework, the buyer chooses as if playing a dynamic game against his future selves at subsequent decision nodes. These selves share the same type and preference and are ultimately subject to the same realized allocation and transfer. At each decision node, the active self evaluates the continuation compound lottery induced from that node onward according to $\mathcal U$.

We conclude this section with three illustrative specifications of $\mathcal U$ extending $U$. These examples are not exhaustive, and our framework also permits hybrid evaluations. For instance, the buyer may first reduce a multistage lottery to a two-stage lottery and then evaluate the resulting lottery recursively.

\medskip

\noindent \textbf{Recursive Utility Model:} We begin with the recursive utility (RU) model, which preserves DC and serves as an important benchmark for our analysis in Section~\ref{section_imp_RU}. 
Formally, we extend the two-stage framework of \citet{Segal1990} and \citet{Dillenberger2010} to  $K$-stage lotteries by induction. Recall that $U$ denotes the buyer’s utility function over single-stage lotteries.  For a  simple $K$-stage  lottery $l^K = (l_j^{K-1}, p_j)_{j=1}^M$, define its \emph{recursive utility} $\mathcal{U}^R(l^K)$  by

\[
\mathcal{U}^R(l^K) = U\Bigl( \bigl(\mathcal{U}^R(l_j^{K-1}), p_j\bigr)_{j=1}^M \Bigr).
\]
Intuitively, the buyer evaluates a $K$-stage lottery by replacing each continuation lottery at the final stage with its certainty equivalent, thereby generating a $(K-1)$-stage lottery. Iterating this procedure reduces the original compound lottery to a single-stage lottery, which is then evaluated by $U$. Although the definition is written for the restriction of $\mathcal{U}^R$ on $\Delta^K(Z)$, there is a unique continuous extension to $\mathcal{L}^K(Z)$ as demonstrated by \citet[p.428]{Grant2000}.

We illustrate how $\mathcal{U}^R$ may violate ROCL.  Consider a two-stage lottery $l^2 = (l, p; 0, 1 - p)$ with  $l = (1, q; 0, 1 - q)$. Recall that  the buyer’s valuation of $l$ is $U(l) = g(q)$. Then 
$\mathcal{U}^R(l^2) = U((g(q), p; 0, 1 - p)) = g(p)g(q).$
This valuation differs from that of the reduced single-stage lottery $\overline{l^2} = (1, pq; 0, 1 - pq)$ with 
$\mathcal{U}^R(\overline{ l^2})=U(\overline{l^2})=g(pq)$. In general, $g(pq) \neq g(p)g(q)$. For this lottery, the buyer prefers \textit{one-shot resolution of uncertainty} when $g(pq)>g(p)g(q)$ and \textit{gradual resolution of uncertainty} when $g(pq)<g(p)g(q)$ \citep{Dillenberger2010}.\footnote{For example, let $g(x)=\frac12 x^2+\frac12 x$. In this case, we have $g(pq)>g(p)g(q)$ for all $p,q\in(0,1)$.  Thus, the agent is willing to pay a strictly positive amount to receive the single-stage lottery $\overline{l^2}$ instead of the two-stage lottery $l^2$, even though both lotteries produce identical payoff distributions.}

\bigskip

\noindent \textbf{Multi-Self Model:}
Another prominent information preference is the multi-self model, which captures dynamic inconsistency while retaining ROCL.\footnote{In a broad sense, any model that violates DC can be interpreted as a multi-self model. We use the term in the narrower and more customary sense, referring to the specification that retains ROCL.} For a $K$-stage lottery $l^K$, let $\overline{l^K}$ denote the single-stage lottery with the same payoff distribution as $l^K$. The current self evaluates $l^K$ by
$\mathcal U^M(l^K)=U(\overline {l^K})$.  
Thus, compound lotteries with the same reduced payoff distribution are evaluated identically. In a dynamic mechanism, however, uncertainty may be gradually resolved before all choices are made. We then view the buyer as a sequence of selves and analyze their behavior by backward induction: each self maximizes his current evaluation of the continuation compound lottery, taking the future selves' choices as given.

To illustrate how the multi-self model may violate DC, consider the same two-stage lottery as above: $l^2=(l,p;0,1-p)$ with $l=(1,q;0,1-q)$. Since the model satisfies ROCL, the stage-1 self evaluates $l^2$ by its reduced lottery and assigns value $g(pq)$. Conditional on reaching the branch $l$, the stage-2 self evaluates $l$ at $U((1,q;0,1-q))=g(q)$ and is indifferent between keeping $l$ and replacing it with the sure payoff $g(q)$. This branch-wise replacement induces the ex ante lottery $l'=(g(q),p;0,1-p)$, which the stage-1 self evaluates at $g(p)g(q)$. Thus, when $g(pq)\neq g(p)g(q)$, a change that is neutral for the stage-2 self is not neutral for the stage-1 self, so DC fails.

\bigskip

\noindent \textbf{Belief-Based Utility:} 
The preceding two examples are polar departures from expected utility: RU preserves DC while relaxing ROCL, whereas the multi-self model preserves ROCL while relaxing DC. Our framework also accommodates preferences that violate both axioms. As an illustration, consider a belief-based utility specification adapted from \citet{DillenbergerRaymond20}. For ease of exposition, we focus on two-stage lotteries; the construction extends readily to $K$-stage lotteries. For a two-stage lottery $l^2$, let $l$ denote the random continuation lottery realized after the first stage, and let $z$ denote the final payoff drawn from $l$. The associated belief-based utility is
\begin{equation}\label{eq_ABB}
   \mathcal{U}^{BB}(l^2) = U(\overline{l^2}) + \mathbb{E}_{l^2}\, \nu (\overline{l^2},l) + \mathbb{E}_{l^2}\,\mathbb{E}_{l}\: \nu (l,\delta_{z})-\mathbb E_{\overline{l^2}}\nu(\overline{l^2},\delta_z),
\end{equation}
where $\nu:\mathcal L(Z)\times\mathcal L(Z)\to\mathbb R$. This specification may overlap with the RU and multi-self models, but generally need not coincide with either.

Intuitively,  the first term in (\ref{eq_ABB}) is the material utility of the reduced payoff lottery. The second term captures stage-1 belief-based utility: the expected utility from ending stage 1 with posterior belief $l$, given prior belief $\overline{l^2}$ at the beginning of stage 1. The third term represents stage-2 
belief-based utility: the expected utility from ending stage 2 with degenerate posterior belief $\delta_z$, given prior belief $l$ at the beginning of stage 2. The last term subtracts the belief-based utility of one-shot resolution. The flexibility of $\nu$ allows utility to depend on the level of posterior beliefs, as in \citet{CaplinLeahy01}, or on changes in beliefs across stages, as in \citet{koszegirabin2009}. The latter feature is closely related to expectations-based reference dependence, with the first argument of $\nu$---the prior belief---playing the role of a reference point.\footnote{For related applications of expectations-based reference dependence to monopoly pricing and dynamic auctions, see \citet{HeidhuesKoszegi2014} and \citet{Balzer2022}.}

\section{Mechanisms}\label{section_mechanism}

\subsection{General Mechanisms and Solution Concept}
\label{section_general_mechanisms}

Following \citet{Machina1989}, we assume that the sequential resolution of risk within a dynamic mechanism entails no direct time cost and therefore no discounting. The allocation of the object, transfers, and any associated consumption occur only after the mechanism concludes. Hence, behavior in a dynamic mechanism is governed solely by the buyer's preference over compound lotteries, $\mathcal U$, and not by impatience or planning benefits.

The seller can commit to any finite-stage randomized mechanism. In a multistage mechanism, the buyer may make decisions at multiple stages, and the available actions may depend on past actions and public randomization. For conciseness, formal definitions of general indirect mechanisms and buyer strategies are deferred to \hyperref[oa:indirect]{Online Appendix~\RN{2}.1}.

As discussed in Section~\ref{section_info}, we assume that the buyer is sophisticated and model his decision problem as an intrapersonal dynamic game induced by the mechanism. We use pure-strategy subgame perfect Nash equilibrium (SPNE) as the solution concept. A pure strategy specifies, for each type and each decision history at which the buyer acts, an action from the set of available actions. After the buyer's type $\theta$ is realized, the buyer is represented by a sequence of selves, one at each decision stage. All selves know $\theta$, share the same underlying preference $\mathcal U$, and are ultimately subject to the same realized allocation and transfer. A strategy profile is a SPNE if, after every decision history, the active self chooses an action from the set of available actions that maximizes his continuation utility, taking as given the continuation strategies of future selves and the mechanism-specified randomization.

This formulation applies regardless of whether $\mathcal U$ satisfies DC. If $\mathcal U$ violates DC, different selves may rank continuation plans differently; SPNE captures sophistication by requiring each self to correctly anticipate the equilibrium behavior of future selves. If $\mathcal U$ satisfies DC, as in the recursive utility model, preferences are aligned across selves, and the intrapersonal game collapses to the standard single-agent dynamic choice problem.

The restriction to pure strategies entails no loss for our main results: pure strategies suffice to approximately implement any desired allocation rule and any feasible surplus splits. The revelation principle can also be extended to mixed strategies.

\subsection{Direct Mechanisms and Revelation Principle}\label{subsec:RP}

Before establishing the revelation principle, we introduce a notion of social choice functions tailored to our setting. Recall that a deterministic outcome is a pair $s=(\alpha,\tau)\in S$, where $\alpha\in\{0,1\}$ is the allocation  and $\tau\in[-\bar{\tau},\bar{\tau}]$ is the transfer from the buyer to the seller.

\begin{definition} A social choice function is a mapping $\rho: \Theta \rightarrow \Gamma(S)$ that assigns to each type $\theta\in\Theta$  a compound lottery $\gamma \in \Gamma(S)$. \end{definition} 

In the standard formulation of \citet{Myerson1981}, a social choice
function need only specify an allocation probability and an expected
transfer for each type. While this entails no loss of generality
in a risk-neutral EU setting, it is too restrictive for ours. Risk aversion makes the distribution of monetary payoffs relevant, while non-EU preferences make the manner in which uncertainty is resolved potentially relevant as well. Thus, compound lotteries give the seller additional instruments that must be incorporated into the design problem.

Our definition implicitly assumes that the realization at each stage
of a compound lottery is immediately revealed to the buyer. The timing
of disclosure matters because the buyer's continuation evaluation
depends on the information available at the time of choice. If a
mechanism instead withholds some realizations until later, the induced
compound lottery reflects when these realizations are disclosed rather
than when they are drawn. For instance, consider a two-stage mechanism
in which no information about either random draw is revealed until
the end of the second stage. From the buyer's perspective, this
effectively induces a single-stage lottery.

We next establish that there is no loss of generality in
restricting attention to direct mechanisms. A \emph{$K$-stage direct mechanism} requires the buyer to report his type in each of $K$ stages. Let $\hat{\boldsymbol{\theta}} = (\hat{\theta}^1, \hat{\theta}^2, \dots, \hat{\theta}^K)$ denote the reporting profile. In each stage $k$, after receiving the buyer's report, the seller independently draws a random number $r^k\in[0,1]$ from the uniform
distribution and immediately reveals it to the buyer.\footnote{This representation of randomization is without loss of generality, since any randomization device can be equivalently represented by a uniform random variable \citep{halmos1942}.} Given $\hat{\boldsymbol{\theta}}$, the mechanism specifies an allocation rule $P(\hat{\boldsymbol{\theta}}): [0,1]^K \rightarrow \{0,1\}$ and a transfer rule $B(\hat{\boldsymbol{\theta}}): [0,1]^K \rightarrow [-\bar{\tau},\bar{\tau}]$, both as functions of the  realized random draws $\boldsymbol{r} = (r^1, \dots, r^K)$. We denote the $K$-stage direct mechanism by $(P,B)$. 

For each $1\leq k\leq K$, let
$\hat{\boldsymbol{\theta}}^k = (\hat{\theta}^1, \dots, \hat{\theta}^k)$
and $\boldsymbol{r}^k = (r^1, \dots, r^k)$ denote the vectors of reports
and random draws up to stage $k$, respectively. The history up to
stage $k$ is then $h^k = (\hat{\boldsymbol{\theta}}^k, \boldsymbol{r}^k)$, with $h^0 = \emptyset$ representing the null history. Moreover, for any history $h^{k-1}$, let 
\[
\left( P_\theta(\theta^\prime \mid h^{k-1}),\; B_\theta(\theta^\prime \mid h^{k-1}) \right)
\]
denote the continuation compound lottery faced by the 
type-$\theta$  buyer at stage $k$ (i.e., by the stage-$k$ self) when he reports $\theta^\prime$ at stage $k$ and expects all future selves to report truthfully.\footnote{Formally, $\left( P_\theta(\theta^\prime \mid h^{k-1}),\; B_\theta(\theta^\prime \mid h^{k-1}) \right)$ is a random variable that depends on realizations of the random draws $r^k,...,r^K$, and it induces a $(K-k+1)$-stage lottery. With a slight abuse of notation, we do not distinguish between a random variable and the compound lottery it induces. See Appendix \ref{appendix_CRA} for a detailed discussion.}

For a given $K$-stage direct mechanism $(P, B)$, let $P(\hat{\boldsymbol{\theta}}, \boldsymbol{r}) \in \{0,1\}$ and $B(\hat{\boldsymbol{\theta}}, \boldsymbol{r})$ denote the ex-post allocation and transfer, respectively, given the reporting profile $\hat{\boldsymbol{\theta}}$ and the realization of random draws $\boldsymbol{r}$. Then, the \textit{ex-post payoff}—that is, the realized payoff  of the buyer after all uncertainty is resolved—is given by
$
u(\theta, \hat{\boldsymbol{\theta}}, \boldsymbol{r}) = \theta\, P(\hat{\boldsymbol{\theta}}, \boldsymbol{r}) - B(\hat{\boldsymbol{\theta}}, \boldsymbol{r}),
$
where $\theta$ is the agent’s true type and $\hat{\boldsymbol{\theta}}$ is the reporting profile.

The utility of the stage-$k$ self with true type $\theta$, after history $h^{k-1}$, from reporting $\theta'$ and expecting all future selves to report truthfully is

\[
V(\theta, \theta^\prime \mid h^{k-1}) = \mathcal{U}\Bigl(\theta P_\theta(\theta^\prime \mid h^{k-1}) - B_\theta(\theta^\prime \mid h^{k-1})\Bigr).
\]
 For simplicity, let
$
V(\theta \mid h^{k-1}) \equiv V(\theta, \theta \mid h^{k-1})
$
denote the utility when the stage-$k$ self reports truthfully.  We also write  $V(\theta,\theta^\prime)=V(\theta, \theta^\prime \mid h^0)$ and $V(\theta)=V(\theta \mid h^0)$.

A direct mechanism $(P, B)$ satisfies \textit{stage-wise incentive compatibility} (\textit{IC-k}, $k=1,\ldots,K$) if, after every history $h^{k-1}$, including histories
following earlier misreports, the stage-$k$ self weakly prefers truthful reporting to any misreport, given future truth-telling:
\[
V(\theta \mid h^{k-1}) \geq V(\theta, \theta^\prime \mid h^{k-1}), \quad \forall \theta, \theta^\prime \in \Theta.
\]

Similarly, \emph{stage-wise individual rationality}  (\textit{IR-k}) requires that  at each stage $k$, truthful continuation utility be nonnegative after every history $h^{k-1}$:
\[
V(\theta \mid h^{k-1}) \geq 0, \quad \forall \theta \in \Theta.
\]
A direct mechanism is IC (IR) if it satisfies IC-$k$
(IR-$k$) for every $k$. In the dynamic mechanism design literature, it is common to impose the participation constraint only at the initial stage, but our full-surplus-extraction results hold under the stronger stage-wise requirement.

We are now ready to state the revelation principle. We say that a social choice function $\rho$ is \emph{implementable} if it can be induced by a pure-strategy SPNE of some mechanism; it is implementable by a direct mechanism if it can be induced by some IC direct mechanism.

\begin{proposition}\label{prop:RP2}
If a social choice function $\rho$ is implementable by a $K$-stage mechanism, then there exists a $K$-stage direct mechanism $(P, B)$ that implements it.
\end{proposition}

The intuition is as follows. Any $K$-stage mechanism induces an intrapersonal game among the buyer's successive selves. The direct mechanism replicates the equilibrium behavior of this game by asking
each self to report the buyer's type and simulating the equilibrium action of the reported type at the corresponding history. Truthful reporting therefore reproduces the equilibrium path of the original mechanism. Moreover, at every history, any misreport corresponds to a feasible deviation by the corresponding self in the original mechanism, which cannot be profitable by the definition of SPNE. The proof is in
\hyperref[oa:revelation]{Online Appendix~\RN{2}.2}.

\section{Implementable Mechanisms}\label{section_imp}

Having established that it is without loss to restrict attention
to dynamic direct mechanisms, we now turn to the characterization
of implementable mechanisms.  Directly analyzing the entire class of such mechanisms requires tracking continuation incentives after all histories, which quickly becomes unwieldy as the horizon grows. We therefore proceed in two steps.  First, we analyze the recursive utility (RU) benchmark, for which dynamic consistency permits a complete characterization of implementable %
mechanisms. We then use this characterization to study general information preferences that share the same risk preference.

For later use, we define a class of mechanisms that insure truthful agents against all future payoff risk. Recall that 
$
\left( P_\theta(\theta^\prime \mid h^{k-1}),\; B_\theta(\theta^\prime \mid h^{k-1}) \right)
$
denotes the continuation compound lottery received by the stage-$k$ self after history $h^{k-1}$, given that he reports $\theta^\prime$ at stage $k$ and all future selves report truthfully as type $\theta$. 

\begin{definition}\label{defn:fullinsurance}
A direct mechanism $(P,B)$ is a \textbf{full-insurance mechanism} if, for every stage $k$, every history $h^{k-1}$, and every type $\theta$, the continuation payoff from reporting truthfully from stage $k$ onward is constant across all future realizations of uncertainty. That is, given history $h^{k-1}$, the realization of $\theta P_\theta(\theta \mid h^{k-1})
-
B_\theta(\theta \mid h^{k-1})$ does not depend on $(r^k,\dots,r^K)$.
\end{definition}

After any history of a full-insurance mechanism, a truthful stage-$k$ buyer faces no risk in his continuation payoff, provided that all future selves also report truthfully. The allocation itself may still be random, but the transfer offsets the allocation risk. 
Specifically, given history  $h^{k-1}$, the realized transfer must be $\theta - V(\theta\mid h^{k-1})$ when the buyer receives the object, and $-V(\theta\mid h^{k-1})$ otherwise. These transfers ensure that the buyer's continuation payoff is constant across realizations of the allocation lottery.

Importantly, in any implementable full-insurance mechanism, the current self---after any history and expecting all future selves to report truthfully---faces a particularly simple choice. He can either report truthfully and secure a constant payoff, or misreport and get a single-stage lottery, since truthful reporting from the next stage onward yields constant continuation payoffs.

\subsection{Benchmark: Recursive Utility}\label{section_imp_RU}

Since the RU model is dynamically consistent, the truthful outcome of any dynamic direct mechanism can be replicated with a direct mechanism that solicits only an initial report. We refer to these as \emph{single-report direct mechanisms}. Unlike in the EU benchmark, such a mechanism must still specify the compound lottery over outcomes, rather than only its reduced single-stage distribution, because an RU agent does not reduce compound lotteries. Incentive compatibility then need only be imposed at the initial reporting stage.

Formally, take any direct mechanism $(P,B)$. We replace it with a single-report direct mechanism $(Q,T)$ that solicits only an initial report while preserving the same on-path compound lottery. For any report $\hat{\theta}\in\Theta$, define
\[
Q(\hat{\theta},\boldsymbol r)=P((\hat{\theta},\ldots,\hat{\theta}),\boldsymbol r)
\quad\text{and}\quad
T(\hat{\theta},\boldsymbol r)=B((\hat{\theta},\ldots,\hat{\theta}),\boldsymbol r),
\]
where $(\hat{\theta},\ldots,\hat{\theta})$ denotes the constant reporting profile and $\boldsymbol r$ is the sequence of random draws. Thus, $Q(\hat{\theta}):[0,1]^K\to\{0,1\}$ and $T(\hat{\theta}):[0,1]^K\to [-\bar{\tau},\bar{\tau}]$ specify, respectively, the allocation and transfer as functions of the random draws. We refer to $Q(\hat{\theta})$ as the \emph{allocation lottery} assigned to report $\hat{\theta}$. This is a compound lottery over $\{0,1\}$ whose timing of uncertainty resolution is inherited from the original dynamic mechanism. The single-report direct mechanism $(Q,T)$ delivers utility $V(\theta)$ if the buyer truthfully reports $\theta$. If $(P,B)$ is implementable for an RU buyer, then $(Q,T)$ preserves the same on-path compound lottery and remains incentive compatible.

It will be useful to introduce two values associated with each allocation lottery. Recall that $Q(\hat{\theta})$ is an  allocation lottery over $\{0,1\}$, which can also be 
interpreted as a compound lottery paying one monetary unit when the object is allocated and zero otherwise. Let $-Q(\hat{\theta})$ denote the corresponding unit-loss compound lottery over $\{-1,0\}$ that pays $-1$ when $Q(\hat{\theta})$ yields $1$ and $0$ otherwise. Define
\[
\underline m(\hat{\theta}):=\mathcal U^R(Q(\hat{\theta})),
\qquad
\overline m(\hat{\theta}):=-\mathcal U^R(-Q(\hat{\theta})).
\]

\noindent Thus, $\underline m(\hat{\theta})$ measures the value of the unit-gain lottery $Q(\hat{\theta})$, while $\overline m(\hat{\theta})$ measures the cost of the corresponding unit-loss lottery $-Q(\hat{\theta})$. %
Recall that risk-averse CRA preferences evaluate any one-stage payoff lottery at no more than its expected value, and recursive utility inherits this property by induction. Let $|Q(\hat{\theta})|$ denote the reduced allocation probability under $Q(\hat{\theta})$. Then
\[
\mathcal U^R(Q(\hat{\theta}))\leq |Q(\hat{\theta})|
\quad\text{and}\quad
\mathcal U^R(-Q(\hat{\theta}))\leq -|Q(\hat{\theta})|.
\]
It follows that $\overline m(\hat{\theta})\geq \underline m(\hat{\theta})$. This gap captures the buyer's asymmetric evaluation of upside and downside risk.

We are now ready to state the implementability result for the RU benchmark. For any allocation rule $Q$ and %
utility function $V$, we say that the pair $(Q,V)$ is \emph{implementable} if some IC direct mechanism induces $Q$ and gives type $\theta$ utility $V(\theta)$ under truthful reporting.

\begin{proposition}
\label{prop:Rimplementability}
Suppose $U$ exhibits risk-averse CRA and $\mathcal U=\mathcal U^R$ extends $U$. Fix any pair $(Q,V)$ with
$V(0)\in[1-\bar{\tau},\bar{\tau}-1]$.\footnote{This restriction ensures that the constructed mechanism has transfers in $[-\bar{\tau},\bar{\tau}]$.} Then $(Q,V)$ is implementable if and only if the following conditions hold:
\begin{enumerate}
    \item[(i)] for every $\theta>\theta'$, $\overline m(\theta)\geq \underline m(\theta')$;

    \item[(ii)] for every $\theta>\theta'$, 
    \[
    (\theta-\theta')\,\underline m(\theta')
    \;\le\;
    V(\theta)-V(\theta')
    \;\le\;
    (\theta-\theta')\,\overline m(\theta);
    \]
\end{enumerate}
Moreover, whenever these conditions hold, there exists a single-report mechanism that implements $(Q,V)$ and fully insures truthful buyers.
\end{proposition}

Proposition~\ref{prop:Rimplementability} gives necessary and sufficient conditions for implementability, yielding a Myersonian link between the buyer's information rent and the allocation rule. %

There are two important departures from the risk-neutral benchmark. First, the %
 allocation rule records not merely the reduced allocation probability but rather the full allocation lottery $Q(\theta)$, because an RU agent cares about how allocation uncertainty is resolved over time. Holding fixed the probability of receiving the object, different allocation lotteries can generate different values of $\underline m(\theta)$ and $\overline m(\theta)$, and therefore different incentive constraints. 

Second, unlike the envelope equation in \citet{Myerson1981}, the allocation rule does not pin down an essentially unique payoff function. Instead, it determines upper and lower bounds on feasible payoff differences, as in condition (ii). This gap arises from the asymmetric evaluation of upside and downside risks under risk aversion: for a given allocation lottery, the value of a unit gain, $\underline m(\theta)$, is weakly smaller than the cost of a unit loss, $\overline m(\theta)$.

The bounds in condition (ii) have an intuitive interpretation. A downward deviation exposes a high type to a gain lottery: relative to the lower type he mimics, he gains $\theta-\theta'$ whenever the lower report's allocation lottery assigns the object. The value of a unit gain under this allocation lottery is given by $\underline m(\theta')$. Conversely, an upward deviation exposes a low type to a loss lottery: relative to the higher type he mimics, he loses $\theta-\theta'$ whenever the higher report's allocation lottery assigns the object. The cost of a unit loss under this allocation lottery is given by $\overline m(\theta)$. Incentive compatibility therefore requires payoff differences to lie between these two bounds.

Condition (i) is the generalized monotonicity, or no-crossing, condition. For any $\theta>\theta'$, the feasible interval for $V(\theta)-V(\theta')$ in condition (ii) is nonempty only if the lower bound associated with the lower report does not exceed the upper bound associated with the higher report: $\overline m(\theta)\geq \underline m(\theta')$. 
Since both $\underline m$ and $\overline m$ are determined by $Q$, this imposes a restriction on the allocation rule alone. Intuitively, the allocation lottery assigned to the lower report cannot be too attractive relative to that assigned to the higher report.

Importantly, condition (i) is generally weaker than the usual monotonicity requirement on reduced allocation probabilities: since $\underline m(\theta)\leq|Q(\theta)|\leq\overline m(\theta)$, nondecreasing reduced allocation probabilities imply condition (i). Under risk neutrality, $\underline m(\theta)=\overline m(\theta)=|Q(\theta)|$, so the two conditions coincide. Under strict risk aversion, however, the wedge between the two margins relaxes this requirement. As a result, condition (i) may hold even when reduced allocation probabilities are not monotone.
For instance, in the single-stage case, condition (i) becomes $1-g(1-|Q(\theta)|)\geq g(|Q(\theta')|)$, which may hold even when $|Q(\theta)|<|Q(\theta')|$, provided the two allocation probabilities are sufficiently close. As we show in the next section, once multi-stage allocation lotteries are allowed, the permissible reversal in reduced allocation probabilities can be made arbitrarily large: the lower margin $\underline m$ can be driven arbitrarily close to $0$, while the upper margin $\overline m$ can be driven arbitrarily close to $1$. Thus, condition (i) becomes asymptotically compatible with essentially any reduced allocation rule.

Finally, the full-insurance implementation in Proposition~\ref{prop:Rimplementability} relies on constant risk aversion: the premium the buyer is willing to pay to insure an allocation-contingent payoff risk does not depend on the baseline payoff level and is proportional to the size of the risk. These properties allow transfers to be adjusted so that any implementable $(Q,V)$ can also be implemented with a full-insurance mechanism. We highlight this implementation because it is on-path risk-sharing efficient: when the buyer reports truthfully, payoff risk is fully absorbed by the risk-neutral seller. Payoff risk remains only following misreports, where it is used to discipline deviations.

If attention is restricted to single-stage allocation lotteries
with monotone reduced allocation probabilities,
Proposition~\ref{prop:Rimplementability} recovers the payoff bounds
and the full-insurance implementation of
\citet[Propositions~2 and~3]{Gershkov2022}.\footnote{In this case, the payoff bounds can be written in differential form as $g(|Q(\theta)|)\leq V'(\theta)\leq 1-g(1-|Q(\theta)|)$ almost everywhere.} 
Our characterization extends to compound allocation lotteries and does not require monotonicity of reduced allocation probabilities.  Thus, even when the reduced allocation probability is fixed, the designer can change the timing of uncertainty resolution and thereby alter the relevant incentive constraints. In this sense, the allocation choice becomes \textit{multidimensional}: the designer chooses not only the probability of allocation, but also the compound lottery through which that probability is implemented.  The next example  formalizes the mechanism behind the introductory example and illustrates why this additional dimension matters.
\vspace{-2mm}
\paragraph{Example 1, continued.}
Consider a two-type environment with $\theta_L<\theta_H$, and suppose $g(p)=\frac{1}{2}p^2+\frac{1}{2}p$. Then $g(pq)>g(p)g(q)$ for all $p,q\in(0,1)$.

Consider a single-report direct mechanism. Reporting $\theta_H$ gives the buyer the object with probability one and requires a deterministic
transfer $t_H$. Reporting $\theta_L$ gives the buyer one of the two lotteries illustrated in Figure~\ref{fig:intro-example} of Example 1, with the sale price replaced by $\theta_L$. In both cases, the reduced allocation probability after reporting $\theta_L$ is $1/4$, and a truthful low type receives zero payoff.

If the low report induces the single-stage lottery, a high type reporting $\theta_L$ obtains $\theta_H-\theta_L$ with probability $1/4$ and $0$ otherwise. His deviation value is therefore $g(1/4)(\theta_H-\theta_L)$, so the largest $t_H$ deterring this downward deviation is $t^1_H=\theta_H-g(1/4)(\theta_H-\theta_L)$. If instead the low report induces the two-stage lottery, the reduced allocation probability is unchanged, but under RU the high type values the same deviation at $g(1/2)^2(\theta_H-\theta_L)$. The largest IC transfer is then $t^2_H=\theta_H-g(1/2)^2(\theta_H-\theta_L)$. Since $g(1/4)>g(1/2)^2$, we have $t^2_H>t^1_H$.

Thus, two allocation lotteries with the same reduced allocation probability can generate different incentive constraints. Under RU, the high type prefers one-shot resolution of this allocation risk. Gradual resolution therefore reduces the value of mimicking the low type, allowing the seller to extract more surplus. This reveals an additional dimension of the allocation choice that is irrelevant under the EU benchmark. As we show below, this insight extends to more general information preferences.

\subsection{General Information Preferences}

We next show that RU provides a ``worst-case'' benchmark for implementability: any pair $(Q,V)$ satisfying the RU implementability conditions can also be implemented under any information preference with the same risk preference. Recall that $\overline m(\theta)$ and $\underline m(\theta)$ are the RU margins associated with the allocation lottery $Q(\theta)$.

\begin{theorem}
\label{thm:generalimplementability}
Suppose $U$ exhibits risk-averse CRA and $\mathcal U$ extends $U$. Fix any pair $(Q,V)$ with
$V(0)\in[1-\bar{\tau},\bar{\tau}-1]$. If the following conditions hold:
\begin{enumerate}
    \item[(i)] for every $\theta>\theta'$, $\overline m(\theta)\geq \underline m(\theta')$;

    \item[(ii)] for every $\theta>\theta'$,
    \[
    (\theta-\theta')\,\underline m(\theta')
    \le
    V(\theta)-V(\theta')
    \le
    (\theta-\theta')\,\overline m(\theta);
    \]
\end{enumerate}
then $(Q,V)$ is implementable under $\mathcal U$. Moreover, whenever these conditions hold, there exists a single full-insurance mechanism that implements $(Q,V)$ for every such  $\mathcal U$.
\end{theorem}

Theorem~\ref{thm:generalimplementability} clarifies which departure from EU is more constraining for the seller. From the seller's perspective, the most challenging case is a buyer who cares intrinsically about the structure of risk resolution in a dynamically consistent manner, as in the RU benchmark. Dynamically inconsistent buyers are weakly 
easier to exploit: they can at least be induced to behave as if they evaluated the structure of risk resolution in the same way as an RU buyer, and can therefore be exploited in the same way. 

The idea is as follows. All information preferences considered here agree on the evaluation of single-stage payoff lotteries; they differ only in how they evaluate the timing of uncertainty resolution in compound lotteries. A  full-insurance mechanism neutralizes this difference.  Here, full insurance means the history-by-history requirement in Definition~\ref{defn:fullinsurance}. It extends the single-report full-insurance implementation used for the RU benchmark: rather than soliciting only an initial report, the mechanism solicits a report at every stage and insures the buyer against all future payoff risk whenever he reports truthfully from the current stage onward, even after earlier misreports. Thus, after any history, the active self faces a static decision: report truthfully and obtain a constant payoff, or misreport and face a single-stage payoff lottery. Since this comparison involves only single-stage risk, every information preference extending the same risk preference ranks these alternatives in the same way.

The argument proceeds by backward induction. At the final stage, incentive compatibility follows directly from this static comparison. Moving one step back, the active self anticipates that future selves will report truthfully and receive insured continuation payoffs. Hence his own deviation again induces only a single-stage payoff lottery. Repeating this logic back to the initial stage shows that the full-insurance mechanism makes the first-stage self evaluate the relevant reporting options exactly as an RU buyer would. Hence the same mechanism  implements the on-path allocation-payoff pair $(Q,V)$ without requiring
the seller to know the buyer's information preference. We illustrate the idea below with a multi-self agent.

\vspace{-2mm}

\paragraph{Example 2.}

We continue with the two-type environment in Example~1, where $\theta_L<\theta_H$ and $g(p)=\frac12p^2+\frac12p$. Recall that under RU, the single-report mechanism assigns the high type the object with probability one at price $\theta_H-(\theta_H-\theta_L)g(\frac12)^2$ and the low type the two-stage lottery in Figure~\ref{fig:intro-example} with reduced probability $\frac14$, paying $\theta_L$ upon allocation.

This single-report mechanism fails for a multi-self buyer. A high type reporting $\theta_L$ evaluates the reduced lottery at $(\theta_H-\theta_L)g(\frac14)$, which exceeds his truthful payoff $(\theta_H-\theta_L)g(\frac12)^2$. We restore incentive compatibility with a two-stage direct mechanism.
The buyer first reports $\hat\theta^1$, after which $r^1\sim U[0,1]$ is drawn and revealed. He then reports $\hat\theta^2$, followed by an independent draw $r^2\sim U[0,1]$.

If $\hat\theta^1=\theta_H$, the outcome is
$(1,\theta_H-(\theta_H-\theta_L)g(\frac12)^2)$
regardless of the second-stage report and the random draws. If $\hat\theta^1=\theta_L$, the outcome is $(0,0)$ for $r^1>1/2$,
regardless of the second-stage report; for $r^1\leq 1/2$,
the continuation outcomes are given in Table~\ref{tab:example2-ms-2reports}.

\begin{table}[htbp]
\centering
\caption{Continuation outcomes following
$\hat\theta^1=\theta_L$ and $r^1\leq 1/2$.}
\label{tab:example2-ms-2reports}
\medskip
\renewcommand{\arraystretch}{1.3}
\begin{tabular}{c|cc}
 & $r^2\leq \frac12$ & $r^2>\frac12$\\
\hline
$\hat\theta^2=\theta_L$
& $(1,\theta_L)$
& $(0,0)$\\
$\hat\theta^2=\theta_H$
& $(1,\theta_H-(\theta_H-\theta_L)g(\frac12))$
& $(0,-(\theta_H-\theta_L)g(\frac12))$
\end{tabular}
\end{table}

We verify incentives by backward induction. At stage 2, following an initial
report $\theta_L$ and a draw $r^1\leq 1/2$, a high type is indifferent between the two second-stage reports: he evaluates the lottery from reporting $\theta_L$ at
$(\theta_H-\theta_L)g(\frac12)$, while reporting $\theta_H$
gives him this payoff for sure. By seller-favorable tie-breaking,
he reports $\theta_H$. A low type strictly prefers reporting $\theta_L$,
obtaining zero rather than
$(\theta_H-\theta_L)(2g(\frac12)-1)<0$. Following any other history $(\hat\theta^1,r^1)$,
the outcome does not depend on the second-stage report.
Thus, truthful reporting is optimal at stage 2 after every history.

At stage 1, a high type reporting $\theta_L$ anticipates that
his second-stage self will report $\theta_H$, yielding payoff
$(\theta_H-\theta_L)g(\frac12)$ with probability $1/2$ and zero otherwise. His deviation payoff is therefore $(\theta_H-\theta_L)g(\frac12)^2$,
the same as his payoff from truthful reporting.  A low type strictly prefers reporting $\theta_L$, obtaining zero rather than
$-(\theta_H-\theta_L)(1-g(\frac12)^2)<0$. Hence truthful reporting is optimal for both types.

By insuring truthful continuation payoffs after each history,
the mechanism makes each self evaluate his deviation options
as under RU. Thus, the full-insurance mechanism implements the same on-path allocation and payoff profile for a multi-self buyer as the RU mechanism.

We conclude this section with an implication of Theorem~\ref{thm:generalimplementability} for the seller's expected revenue. Recall that $|Q(\theta)|$ is the reduced allocation probability under $Q(\theta)$.

\begin{corollary}
\label{cor:generalrevenuebound}
Suppose $U$ exhibits risk-averse CRA and $\mathcal U$ extends $U$. Fix $Q$ such that both $\underline m$ and $\overline m$ are nondecreasing. Then, for any $V(0)\in[1-\bar\tau,\bar\tau-1]$ and every $R$ satisfying
\[
\int_0^1 \left[
\theta|Q(\theta)|-\overline m(\theta)\frac{1-F(\theta)}{f(\theta)}
\right]dF(\theta)-V(0)
\leq R\leq
\int_0^1 \left[
\theta|Q(\theta)|-\underline m(\theta)\frac{1-F(\theta)}{f(\theta)}
\right]dF(\theta)-V(0),
\]
there exists a single full-insurance mechanism that implements $Q$ and achieves expected revenue $R$ for every information preference $\mathcal U$ that extends $U$.
\end{corollary}

To see why this corollary holds, define
\[
\underline{V}(\theta)=V(0)+\int_0^\theta \underline m(t)\,dt
\qquad\text{and}\qquad
\overline{V}(\theta)=V(0)+\int_0^\theta \overline m(t)\,dt.
\]
Since $\overline m(\theta)\geq \underline m(\theta)$ for every $\theta$ and, by assumption, both $\underline m$ and $\overline m$ are nondecreasing, any convex combination $V^\lambda=\lambda\underline{V}+(1-\lambda)\overline{V}$ with $\lambda\in[0,1]$ satisfies the implementability conditions in Theorem~\ref{thm:generalimplementability}. Hence each pair $(Q,V^\lambda)$ can be implemented by a full-insurance mechanism that works for every information
preference $\mathcal U$ extending $U$. For any such truthful utility function $V^\lambda$, the seller's expected revenue is
\[
R(Q,V^\lambda)
=
\int_0^1 \left[ \theta |Q(\theta)| - V^\lambda(\theta) \right] dF(\theta).
\]
Applying integration by parts yields the revenue bounds in
Corollary~\ref{cor:generalrevenuebound}. Since revenue is affine
in $\lambda$, every intermediate revenue is attainable.\footnote{ Our baseline formulation requires all transfers to occur at the final stage. If upfront payments are allowed, any revenue $R$ satisfying the bounds in Corollary~\ref{cor:generalrevenuebound} with $V(0)\geq 0$ can be achieved by a mechanism satisfying both stage-wise IC and IR. A sufficiently large upfront payment, offset by an equal
reduction in terminal transfers, leaves initial incentives
unchanged while raising all subsequent continuation payoffs.
This is analogous to the bonding argument of
\citet{PavanSegalToikka2014}.} 

By Proposition~\ref{prop:Rimplementability}, for a fixed $Q$ and $V(0)$,
the maximal achievable revenue for an RU buyer equals the upper bound
in Corollary~\ref{cor:generalrevenuebound}.
But this need not be the case for other information preferences,
since Theorem~\ref{thm:generalimplementability} provides only
sufficient conditions for implementability. This distinction becomes immaterial when the seller is unconstrained in the choice of $Q$. In the next section, we show that full-insurance mechanisms satisfying
stage-wise IC and IR can approximate any feasible ex-ante
division of surplus between the buyer and the seller, including full surplus extraction.

\section{Full Surplus Extraction}\label{sect_full}

Having characterized implementable mechanisms, we now turn to
surplus extraction, imposing the additional requirement of
stage-wise individual rationality. In the risk-neutral EU benchmark, the remaining design problem would be to choose the reduced allocation rule. Here, the designer has an additional instrument: holding $|Q(\theta)|$ fixed, she can vary the compound lottery through which allocation uncertainty is resolved. This additional dimension can be used to further reduce the buyer's information rent. The next lemma formalizes the power of this additional instrument. We assume that $g(p)<p$ for all $p\in (0,1)$, which captures \textit{strict risk aversion} over binary risks.

\begin{lemma}
\label{lem:small-ur}
Suppose $U$ exhibits risk-averse CRA  and satisfies $g(p)<p$ for all $p\in (0,1)$, and $\mathcal U=\mathcal U^R$ extends $U$. For every $p\in(0,1)$ and every $\varepsilon>0$, there exists a finite $K$ and a $K$-stage allocation lottery $l_p^K$ with reduced allocation probability $p$ such that
\[
\mathcal U^R(l_p^K)<\varepsilon
\qquad\text{and}\qquad
-\mathcal U^R(-l_p^K)>1-\varepsilon .
\]
\end{lemma}

As before, we identify $l_p^K$ and $-l_p^K$ with the
compound payoff lotteries that pay $1$ and $-1$, respectively,
upon allocation and $0$ otherwise. By the discussion preceding Proposition~\ref{prop:Rimplementability}, the recursive utilities $\mathcal U^R(l_p^K)$ and $-\mathcal U^R(-l_p^K)$ can be interpreted, respectively, as the value of a unit gain and the cost of a unit loss contingent on allocation. The lemma shows that, for the same allocation lottery,
the value of a unit gain can be made arbitrarily small, while the cost of a unit loss can be made arbitrarily close to $1$. This simultaneously lowers the value of mimicking a lower type and raises the cost of mimicking a higher type, thereby relaxing the incentive compatibility constraints faced by the seller.

The first inequality in Lemma~\ref{lem:small-ur} follows from \citet[Proposition~6]{Dillenberger2010}, which shows how gradual resolution of uncertainty can drive recursive utility arbitrarily close to the utility of the worst outcome. Here, we additionally establish the corresponding loss-side inequality relevant for upward incentives: the \textit{same} gradual resolution construction makes the unit-loss lottery nearly as costly as a sure unit loss. The proof is provided in \hyperref[oa:small-ur]{Online Appendix~\RN{2}.4}.

\vspace{-2mm}

\paragraph{Illustration.}
To see the idea behind Lemma~\ref{lem:small-ur}, consider the case with $p=\frac12$. Fix an odd number of stages $K$ and generate $K$ independent fair coin tosses. Consider a $K$-stage payoff lottery $l^K$ that pays $1$ if the number of heads exceeds the number of tails, and $0$ otherwise. By symmetry, the reduced probability of payoff $1$ is exactly $\frac12$ for every odd $K$.

Now consider how an RU agent evaluates this compound lottery. At every nonterminal node, the continuation following $H$ is weakly better than the continuation following $T$. For binary risks, the agent weights the better branch by $g(\frac12)$ rather than by $\frac12$. Under strict risk aversion, $g(\frac12)<\frac12$. Thus, recursively, the agent evaluates the majority-of-heads payoff as if the probability of $H$ were $g(\frac12)$ rather than $\frac12$.
Figures~\ref{fig:majority-objective} and~\ref{fig:majority-perceived} illustrate the construction of $l^3$ and the corresponding recursive evaluation for $K=3$, respectively.

\begin{figure}[h]
\centering

\begin{minipage}[t]{0.48\textwidth}
\centering
\begin{tikzpicture}[>=stealth, thick, scale=0.8, every node/.style={scale=0.75}]

\node (start) [circle, draw] at (0,0) {};

\node (H1) [circle, draw] at (2,1.5) {H};
\node (T1) [circle, draw] at (2,-1.5) {T};

\draw[->] (start) -- node[midway, above] {$\frac12$} (H1);
\draw[->] (start) -- node[midway, below] {} (T1);

\node (H1H2) [circle, draw] at (4,2.25) {H};
\node (H1T2) [circle, draw] at (4,0.75) {T};

\draw[->] (H1) -- node[midway, above] {$\frac12$} (H1H2);
\draw[->] (H1) -- node[midway, below] {} (H1T2);

\node (T1H2) [circle, draw] at (4,-0.75) {H};
\node (T1T2) [circle, draw] at (4,-2.25) {T};

\draw[->] (T1) -- node[midway, above] {$\frac12$} (T1H2);
\draw[->] (T1) -- node[midway, below] {} (T1T2);

\node (H1H2H3) [rectangle, draw] at (6,2.75) {$1$};
\node (H1H2T3) [rectangle, draw] at (6,1.75) {$1$};
\node (H1T2H3) [rectangle, draw] at (6,1.25) {$1$};
\node (H1T2T3) [rectangle, draw] at (6,0.25) {$0$};
\node (T1H2H3) [rectangle, draw] at (6,-0.25) {$1$};
\node (T1H2T3) [rectangle, draw] at (6,-1.25) {$0$};
\node (T1T2H3) [rectangle, draw] at (6,-1.75) {$0$};
\node (T1T2T3) [rectangle, draw] at (6,-2.75) {$0$};

\draw[->] (H1H2) -- node[midway, above] {$\frac12$} (H1H2H3);
\draw[->] (H1H2) -- node[midway, below] {} (H1H2T3);

\draw[->] (H1T2) -- node[midway, above] {$\frac12$} (H1T2H3);
\draw[->] (H1T2) -- node[midway, below] {} (H1T2T3);

\draw[->] (T1H2) -- node[midway, above] {$\frac12$} (T1H2H3);
\draw[->] (T1H2) -- node[midway, below] {} (T1H2T3);

\draw[->] (T1T2) -- node[midway, above] {$\frac12$} (T1T2H3);
\draw[->] (T1T2) -- node[midway, below] {} (T1T2T3);

\end{tikzpicture}
\caption{A three-stage allocation lottery with reduced probability $\frac12$: payoff is $1$ if heads are in the majority, and $0$ otherwise.}
\label{fig:majority-objective}
\end{minipage}
\hfill
\begin{minipage}[t]{0.48\textwidth}
\centering
\begin{tikzpicture}[>=stealth, thick, scale=0.8, every node/.style={scale=0.75}]

\node (start) [circle, draw] at (0,0) {};

\node (H1) [circle, draw] at (2,1.5) {H};
\node (T1) [circle, draw] at (2,-1.5) {T};

\draw[->] (start) -- node[midway, above] {$g(\frac12)$} (H1);
\draw[->] (start) -- node[midway, below] {} (T1);

\node (H1H2) [circle, draw] at (4,2.25) {H};
\node (H1T2) [circle, draw] at (4,0.75) {T};

\draw[->] (H1) -- node[midway, above] {$g(\frac12)$} (H1H2);
\draw[->] (H1) -- node[midway, below] {} (H1T2);

\node (T1H2) [circle, draw] at (4,-0.75) {H};
\node (T1T2) [circle, draw] at (4,-2.25) {T};

\draw[->] (T1) -- node[midway, above] {$g(\frac12)$} (T1H2);
\draw[->] (T1) -- node[midway, below] {} (T1T2);

\node (H1H2H3) [rectangle, draw] at (6,2.75) {$1$};
\node (H1H2T3) [rectangle, draw] at (6,1.75) {$1$};
\node (H1T2H3) [rectangle, draw] at (6,1.25) {$1$};
\node (H1T2T3) [rectangle, draw] at (6,0.25) {$0$};
\node (T1H2H3) [rectangle, draw] at (6,-0.25) {$1$};
\node (T1H2T3) [rectangle, draw] at (6,-1.25) {$0$};
\node (T1T2H3) [rectangle, draw] at (6,-1.75) {$0$};
\node (T1T2T3) [rectangle, draw] at (6,-2.75) {$0$};

\draw[->] (H1H2) -- node[midway, above] {$g(\frac12)$} (H1H2H3);
\draw[->] (H1H2) -- node[midway, below] {} (H1H2T3);

\draw[->] (H1T2) -- node[midway, above] {$g(\frac12)$} (H1T2H3);
\draw[->] (H1T2) -- node[midway, below] {} (H1T2T3);

\draw[->] (T1H2) -- node[midway, above] {$g(\frac12)$} (T1H2H3);
\draw[->] (T1H2) -- node[midway, below] {} (T1H2T3);

\draw[->] (T1T2) -- node[midway, above] {$g(\frac12)$} (T1T2H3);
\draw[->] (T1T2) -- node[midway, below] {} (T1T2T3);

\end{tikzpicture}
\caption{Recursive evaluation of the same three-stage lottery: the better branch is weighted by $g(\frac12)<\frac12$.}
\label{fig:majority-perceived}
\end{minipage}

\end{figure}

For any odd $K$, the recursive utility of the compound lottery is the probability of a majority of successes in $K$
independent draws with success probability $g(\frac12)$. Since $g(\frac12)<\frac12$, the law of large numbers implies that this probability converges to $0$ as $K\to\infty$. This is the force behind the first inequality in Lemma~\ref{lem:small-ur}.

The loss side works in the opposite direction. If the payoff is $-1$ when heads are in the majority and $0$ otherwise, then the branch leading toward more heads is the worse branch. The recursive evaluation therefore assigns weight $1-g(\frac12)>\frac12$ to it. As $K\to\infty$, the agent evaluates this compound lottery as if the loss occurred with probability approaching one, so its recursive utility converges to $-1$. This gives the second inequality in Lemma~\ref{lem:small-ur}.

\medskip

We now use Lemma~\ref{lem:small-ur} to establish our surplus-extraction result. We begin with an intermediate result. Take any reduced allocation rule $q$ and any payoff function $V$ that satisfies $V(0)=0$, is nondecreasing, and increases no faster than type. There always exists a mechanism satisfying stage-wise IC and IR that approximately implements both the reduced allocation rule and the payoff function. Throughout, reduced allocation rules are understood to be Borel measurable.

\begin{proposition}\label{prop:virtual_QV}
Suppose $U$ exhibits risk-averse CRA and satisfies $g(p)<p$ for all $p\in(0,1)$, and suppose $\mathcal U$ extends $U$. Fix any reduced allocation rule $q:\Theta\to[0,1]$. For any payoff function $V$ satisfying
\[
V(0)=0
\quad\text{and}\quad
0\le V(\theta)-V(\theta')\le \theta-\theta'
\quad\text{for all }\theta>\theta',
\]
and any $\varepsilon>0$, there exist a finite $K$ and a $K$-stage full-insurance mechanism satisfying stage-wise IC and IR, with transfers bounded in $[-1,1]$,  with reduced allocation rule $q_\varepsilon$ and truthful payoff function $V_\varepsilon$ such that
\[
\sup_{\theta\in\Theta}|q_\varepsilon(\theta)-q(\theta)|<\varepsilon,
\qquad
\sup_{\theta\in\Theta}|V_\varepsilon(\theta)-V(\theta)|<\varepsilon.
\]
\end{proposition}

The result for arbitrary reduced allocation rules and arbitrary surplus splits then follows. For any truthful payoff function $V$, let $\Pi=\int_0^1 V(\theta)\,dF(\theta)$ denote the buyer's \textit{ex-ante utility}.

\begin{theorem} \label{thm:fullsurplus} 
Suppose $U$ exhibits risk-averse CRA and satisfies $g(p)<p$ for all $p\in (0,1)$, and suppose $\mathcal U$ extends $U$. Fix any $q:\Theta\to[0,1]$ and let
\[
S(q):=\int_0^1 \theta q(\theta)\,dF(\theta)
\]
denote the associated total surplus. Take any $\bar R,\bar\Pi\geq 0$ satisfying $\bar R+\bar\Pi=S(q)$, and any $\varepsilon>0$. There exist a finite $K$ and a $K$-stage full-insurance mechanism, satisfying stage-wise IC and IR, with transfers bounded in $[-1,1]$, reduced allocation rule $q_\varepsilon$, seller's expected revenue $R$, and buyer's ex-ante utility $\Pi$ such that 
\[
\sup_{\theta\in\Theta}|q_\varepsilon(\theta)-q(\theta)|<\varepsilon,
\qquad
|R-\bar R|<\varepsilon,
\qquad
|\Pi-\bar\Pi|<\varepsilon.
\] 

\end{theorem}

\noindent The idea of the proof is as follows. By Lemma~\ref{lem:small-ur}, we can construct a base lottery with reduced allocation probability close to one, gain margin close to zero, and loss margin close to one. By mixing this lottery with its complement, we obtain allocation lotteries $Q_\varepsilon(\theta)$ with a common finite horizon whose reduced probabilities uniformly approximate $q(\theta)$. The implementability bounds become arbitrarily slack: the value of downward deviations becomes negligible, while upward deviations are deterred by a unit-loss margin close to one. We adjust off-path continuation rules to ensure stage-wise IR. The payoff profile can thus be chosen so that the buyer's ex-ante utility is arbitrarily close to $\bar\Pi$. Since the mechanism provides full insurance, the seller receives the residual surplus, yielding expected revenue arbitrarily close to $\bar R$.

Theorem~\ref{thm:fullsurplus} is stated under the quasilinear CRA
specification used in the main analysis, but the
construction of the mechanism relies only on the
buyer's evaluation of binary lotteries. This suggests that the result is not tied to linear utility over deterministic outcomes or to a particular specification of how the buyer jointly evaluates the object and transfers. Indeed, as discussed in Section~\ref{sect:generalpreference}, full surplus extraction extends to a broader class of biseparable preferences with strict probability distortion.

We conclude this section with some remarks. First, Theorem~\ref{thm:fullsurplus} implies that the designer can extract surplus arbitrarily close to the maximum possible level, $\int_0^1 \theta\,dF(\theta)$. To see this, take the target reduced allocation rule to be $q(\theta)=1$ for all $\theta$ and set the target buyer's ex-ante utility to $\bar\Pi=0$. The resulting mechanisms approach both full efficiency
and full surplus extraction. Remarkably, this can be achieved without knowing the buyer's
information preference and with transfers bounded in $[-1,1]$.

Second, the main role of full insurance in our construction is to
make the mechanism robust to the buyer's information preference. Full-surplus extraction can also be achieved without it. To illustrate, we show in \hyperref[oa:winnerpay]{Online Appendix~\RN{2}.5} that if the seller knows $\mathcal U=\mathcal U^R$, \emph{winner-pay} mechanisms, in which transfers are nonnegative and occur only upon allocation, can also achieve  full surplus extraction.

Finally, the apparent contrast between Theorem~\ref{thm:generalimplementability}
and Proposition~\ref{prop:virtual_QV} reflects the distinction between
compound mechanisms and their reduced outcomes. Viewed in terms
of reduced outcomes, the designer appears to have almost unrestricted
design power, subject to the mild slope restrictions on $V$ in
Proposition~\ref{prop:virtual_QV}. This sharply departs from the EU benchmark and raises the question of how much of this power the designer can reliably exercise in practice. At the level of compound allocation--payoff pairs $(Q,V)$, however, the implementability
conditions are analogous to the usual envelope condition in the
risk-neutral EU case and may bind, at least for an RU buyer.
This contrast reinforces our earlier observation that, in non-EU
mechanism design, the relevant design object is the compound outcome,
rather than merely its reduced form. This distinction also provides
the basis for our discussion in Section~\ref{sect:extension}.

\section{Discussion}\label{sect:extension}
As emphasized earlier, we do not interpret full surplus extraction as a literal empirical prediction. Rather, we view it as demonstrating the remarkable power of dynamic risk resolution for screening non-EU agents. The gap between this stark theoretical implication and the presence of information rents in the real world highlights the importance of understanding what may limit this power in practice.

To shed light on this question, this section examines which departures from the baseline model can limit surplus extraction. We
consider two directions.  The first concerns relaxing assumptions about preferences. One might suspect that full surplus extraction relies on the
seller's precise knowledge of the buyer's preferences or on
the particular specification of non-EU preferences in our
baseline model. We show, however, that full surplus extraction is remarkably robust along both dimensions. 

The second direction concerns the complexity of the
mechanisms the designer is willing to use. While the model accommodates diverse ways of evaluating compound lotteries, it still assumes that buyers understand their continuation opportunities and correctly anticipate future choices. A designer may be unwilling to rely on such sophistication in mechanisms involving many stages or elaborate branching structures.  This motivates us to consider simpler mechanisms by restricting the depth and structure of compound lotteries, thereby allowing us to assess their performance without specifying how buyers behave in more complex mechanisms. We show that these restrictions can meaningfully limit surplus extraction. In this sense, unrestricted uncertainty resolution plays a role analogous to that of unlimited liability in \citet{Cremer1988}: both are features of unrestricted design that enable full surplus extraction. \hyperref[OA_proofs]{Online Appendix~\RN{2}} contains additional results and  all proofs.

\subsection{Relaxing Preference Assumptions}

In our baseline model, the seller knows both the buyer's risk
and information preferences. The arguments for
Theorems~\ref{thm:generalimplementability} and~\ref{thm:fullsurplus}
already establish that knowledge of the buyer's information
preference is unnecessary. In the full-insurance construction,
conditional on truthful reporting by future selves, the buyer faces only a comparison between a deterministic payoff and a single-stage lottery at every decision history. The incentive
comparisons thus do not require knowledge of the buyer's information preference. In fact, they do not even require the buyer to have a complete ranking of nontrivial compound lotteries, but only a stable evaluation of deterministic payoffs and single-stage lotteries, together with correct anticipation of future selves' choices.  We next show that both the assumption that the seller knows
the buyer's risk preference and the restriction to the CRA
class can also be relaxed.

\subsubsection{Private Risk Preference}\label{sect:private}
We now show that precise knowledge of the buyer's risk preference
is not essential for full surplus extraction. Suppose the seller knows only that the buyer's risk preference belongs to a finite set $\mathbb U=\{U_1,\ldots,U_N\}$ of risk-averse CRA preferences.  Define $U^*(l):=\max_{U_i\in\mathbb U}U_i(l)$, and let $\mathcal U^{*,R}$ denote its recursive extension. For each allocation lottery  $Q(\theta)$, define the associated margins $\underline m^*(\theta):=\mathcal U^{*,R}(Q(\theta))$ and $\overline m^*(\theta):=-\mathcal U^{*,R}(-Q(\theta))$.

\begin{proposition}
\label{pro:unknowng}
Fix any $(Q,V)$ with $V(0)\in[1-\bar\tau,\bar\tau-1]$. If the following conditions hold:
\begin{enumerate}
    \item[(i)] for every $\theta>\theta'$,
    $\overline m^*(\theta)\geq \underline m^*(\theta')$;

    \item[(ii)] for every $\theta>\theta'$,
    \[
    (\theta-\theta')\underline m^*(\theta')
    \le V(\theta)-V(\theta')
    \le
    (\theta-\theta')\overline m^*(\theta);
    \]
\end{enumerate}
then there exists a single full-insurance mechanism that
implements $(Q,V)$ for every risk preference $U_i\in\mathbb U$
and every information preference $\mathcal U_i$ extending $U_i$.
\end{proposition}

The seller can ensure robustness to all possible risk preferences in $\mathbb U$ by using $U^*$ to bound the utility from deviations. The associated
margins, $\overline m^*(\theta)$ and $\underline m^*(\theta')$,
account for upward and downward deviations, respectively, and
yield sufficient payoff bounds for incentive compatibility
under every $U_i\in\mathbb U$.

For a fixed $Q$, uncertainty about the buyer's risk preference can shrink the set of implementable payoff functions, since the same mechanism must satisfy the incentive constraints for every $U_i\in\mathbb U$. This reduction becomes inconsequential for surplus extraction, however, if every risk preference exhibits strict risk aversion over binary lotteries, i.e., $g_i(p)<p$ for every $U_i\in\mathbb U$ and $p\in(0,1)$.  By spreading the resolution of allocation risk over sufficiently many stages, the seller can make $\underline m^*(\theta')$ arbitrarily close to $0$ and $\overline m^*(\theta)$ arbitrarily close to $1$, uniformly across types.  The robust admissible interval for $V(\theta)-V(\theta')$ thus approaches $[0,\theta-\theta']$.  Hence, the seller can approximately implement any desired reduced allocation rule and any feasible surplus split, including full surplus extraction, without knowing the buyer's exact risk preference.  Indeed, she need not even assume that the buyer's risk preference is fixed: the same mechanism works even if the preference varies across stages, provided it always belongs to $\mathbb U$. See \hyperref[oa:private]{Online Appendix~\RN{2}.6} for the proof and the extraction argument.

\subsubsection{General Non-EU Preferences}\label{sect:generalpreference}

We consider two dimensions of preference generalization.
First, we allow for more general utility over allocations $\alpha$ and transfers $\tau$, beyond the quasilinear specification $\alpha\theta-\tau$. Let $u(\theta,\alpha,\tau)$
denote the utility of a type-$\theta$ buyer from a deterministic
outcome $s=(\alpha,\tau)$. We assume that the buyer prefers
more money to less and weakly prefers receiving the object
at any given transfer. Higher types derive greater utility from receiving the object at any given transfer, but their utility without the object is independent of type.
Formally, $u(\theta,1,\tau)$ is twice continuously
differentiable, with $u_\theta>0$ and $u_\tau<0$, while
$u(\theta,0,\tau)$ is independent of $\theta$, continuous,
and strictly decreasing in $\tau$. Moreover,
$u(\theta,0,\tau)\leq u(\theta,1,\tau)$.
We normalize $u(\theta,0,0)=0$.\footnote{We
further assume that $\bar\tau$ is large enough that
$u(1,1,\bar{\tau})<0$. This ensures that sufficiently large
transfers can make all types strictly worse off than the
outside option.}

Second, we generalize CRA to biseparable preferences.
Formally, $U$ satisfies \emph{biseparability}
if there exists a strictly increasing, continuous, and onto function
$\pi:[0,1]\rightarrow[0,1]$ such that, for any $\theta\in[0,1]$ and $(\alpha,\tau),(\alpha',\tau')\in S$
with $u(\theta,\alpha,\tau)\geq u(\theta,\alpha',\tau')$,
the type-$\theta$ buyer evaluates the single-stage binary lottery
$l=((\alpha,\tau),p;\,(\alpha',\tau'),1-p)$ by
\[
U(l_\theta)=\pi(p)u(\theta,\alpha,\tau)
+(1-\pi(p))u(\theta,\alpha',\tau').
\]
As under CRA, biseparable preferences separate probability weighting $\pi$ from the utility index $u$ in the evaluation of binary lotteries. Unlike under CRA, however,
$u$ may have arbitrary curvature, and biseparability imposes no additional restrictions on the evaluation of lotteries with more than two outcomes. In the context of subjective uncertainty, \citet{GhirardatoMarinacci2001} introduced biseparable preferences
as arguably the most general class of preferences that allows
for the separation of cardinal utility and subjective beliefs. In our context of objective risk, many non-EU models share this probability-weighting representation when restricted to binary lotteries. Examples include, with either linear or nonlinear utility
functions, all rank-dependent utility preferences, a large
class of betweenness preferences \citep{nehring2005notes}
such as Gul's disappointment aversion, the multiple-weighting
preferences of \citet{DeanOrtoleva2017}, and various
mean-dispersion preferences.\footnote{Further examples include the nonlinear-utility
counterparts of all the models in \hyperref[OA_examples]{Online Appendix~\RN{1}}.}

We find that, under recursive utility,
full surplus extraction extends to biseparable
preferences whenever $\pi(p)<p$ for all $p\in(0,1)$.
The formal statement and proof are provided in
\hyperref[oa:general]{Online Appendix~\RN{2}.7}. For the case of unknown risk and information preferences,
we refer interested readers to \citet{RobustFSE2026}, which extends full surplus extraction using full-insurance mechanisms to biseparable preferences and beyond. The key property is local first-order risk aversion at utility levels arbitrarily close
to the outside option, uniformly across possible risk preferences. Within the biseparable class, this property arises from strict probability distortion. The analysis also relaxes consequentialism by allowing risk preferences governing each incentive comparison to vary with decision histories and frames.

\subsection{Constrained Mechanism Design}

The preceding results establish that full surplus extraction
is robust to substantial variation in preferences. They also
shed light on which aspects of the buyer's reasoning are
critical for implementation. Our analysis
does not require the buyer to evaluate complicated compound
lotteries. It does, however, rely on his ability to correctly
anticipate future choices and understand the resulting
continuation prospects. This distinction highlights the
importance of understanding how buyers respond to mechanism
complexity. A designer may be unwilling to rely on such
sophistication in complex mechanisms, even if she would
readily do so in simpler ones.

Modeling limited depth of reasoning in our setting would require specifying how buyers simplify their decision problems and evaluate the resulting prospects. Developing such a model is beyond the scope of this paper.\footnote{Relaxing sophistication need not limit the seller's ability to extract surplus. For instance, naive buyers with dynamically inconsistent preferences may be susceptible to money-pump exploitation \citep[e.g.,][]{green1987making}. Existing approaches to limited foresight \citep[e.g.,][]{Ke2019,PyciaTroyan2023} provide useful starting points. However, applying them in our setting would require addressing how limited foresight interacts with the buyer's evaluation of dynamically resolved risk.} Instead, as a first step, we examine the consequences of restricting the mechanisms the designer can reliably use, focusing on the depth and structure of uncertainty resolution. These restrictions limit the designer's reliance on sophisticated behavior without specifying how buyers would behave in more complex mechanisms. Within the admissible class, we maintain the assumption of sophisticated choice.

\subsubsection{Bounded Depth}\label{sect:finite}
The constructions underlying Theorem~\ref{thm:fullsurplus} use finitely many stages, but their depth may increase as the desired approximation improves. Even when deep lotteries are technologically feasible, a designer may be reluctant to rely on sophisticated behavior over long horizons. We therefore examine the consequences of imposing a fixed upper bound $K$ on the number of stages. Let $\eta=\sup_{p\in[0,1]}[p-g(p)]$ measure the maximal probability distortion. The following proposition bounds the revenue obtainable from an RU buyer.\footnote{An analogous result for multi-self buyers is given in \hyperref[oa:bounded]{Online Appendix~\RN{2}.8}.}

\begin{proposition}
\label{prop:finiteK}
Suppose $U$ exhibits risk-averse CRA and $\mathcal U=\mathcal U^R$ extends $U$. For any finite $K$, the seller's maximal expected revenue among IC and IR mechanisms with at most $K$ stages satisfies
\[
R_K(g)
\leq
\int_0^1
\left[
\theta-\frac{1-F(\theta)}{f(\theta)}
\right]^+
dF(\theta)
+K\eta.
\]
\end{proposition}

The integral is the relaxed risk-neutral virtual-surplus benchmark, which equals optimal risk-neutral monopoly revenue under regularity. Proposition~\ref{prop:finiteK} shows that a mechanism with at most $K$ stages can increase revenue by at most $K\eta$ relative to this benchmark. Thus, full surplus extraction is impossible whenever the gap between full surplus and the benchmark exceeds $K\eta$. When $g$ is close to linear, $\eta$ is small, so many stages are necessary for revenue to approach full surplus. For example, if $F(\theta)=\theta$ and $g(p)=0.01p^2+0.99p$, then $\eta=1/400$ and $R_K(g)\leq 1/4+K/400$. Approaching full surplus, $1/2$, therefore requires at least $100$ stages, and potentially many more.

The result also clarifies the apparent discontinuity at risk neutrality. Under unrestricted design, approximate full surplus extraction is possible whenever $g(p)<p$ for all $p\in(0,1)$,
however close $g$ is to the identity. With a fixed bounded depth, by contrast, the seller's maximal revenue approaches the risk-neutral monopoly benchmark as $\eta$ approaches $0$. Thus, bounded depth eliminates this apparent discontinuity. This parallels \citet{Cremer1988}, where the sharp revenue discontinuity from zero to small correlation relies on unlimited liability.

\subsubsection{Lottery Structure}\label{sect:length}

The number of stages is only one dimension of the risk-resolution process. Another is the structure of the lottery tree. The lotteries used for full surplus extraction involve rich branching structures: even with two branches per stage, the number of possible histories grows exponentially with the number of stages, as illustrated in Figure~\ref{fig:majority-objective}.

To illustrate the role of lottery structure, we consider a simpler class of \textit{stop-or-go} allocation lotteries. At each stage, the mechanism either stops without allocation or continues along a single path, so the number of histories grows only linearly with the number of stages. Formally, a $K$-stage stop-or-go lottery is characterized by continuation probabilities $(q_1,\ldots,q_K)$ and allocates the object if all continuation events occur. Its reduced allocation probability is $\prod_{k=1}^K q_k$, and its recursive value is $\prod_{k=1}^K g(q_k)$.

Stop-or-go lotteries arise naturally in selling environments where waiting for a particular price entails the risk of losing the opportunity to purchase, such as intertemporal sales and Dutch auctions. The compound lottery in Figure~\ref{fig:intro-example} also has this structure and raises revenue relative to its single-stage counterpart. Nevertheless, we show that, under a mild regularity condition on $g$, stop-or-go lotteries cannot achieve approximate full surplus extraction from an RU buyer, even with arbitrarily many stages.

\begin{proposition}\label{prop:binary-path-bound}
Fix $p\in(0,1)$ and suppose $\beta_p:=\sup_{x\in[p,1)}\frac{\log g(x)}{\log x}<\infty$. Then every stop-or-go allocation lottery $Q$ with $|Q|=p$ satisfies $\mathcal U^R(Q)\geq p^{\beta_p}>0$.
\end{proposition}

The condition $\beta_p<\infty$ requires $g(x)\geq x^{\beta_p}$ on $[p,1]$, so continuation probabilities are not distorted too severely. For example, if $g(x)=(1-\lambda)x+\lambda x^2$ with $\lambda\in[0,1]$, then $\beta_p=1+\lambda$, and Proposition~\ref{prop:binary-path-bound} yields $\mathcal U^R(Q)\geq p^{1+\lambda}\geq p^2$. Thus, the recursive value remains bounded away from zero at a fixed   reduced allocation probability, regardless of the number of stages.

Moreover, if $\beta_{1/2}<\infty$, every stop-or-go lottery with reduced allocation probability at least $1/2$ has recursive value at least $2^{-\beta_{1/2}}$. Together with Proposition~\ref{prop:Rimplementability} and individual rationality, this rules out approximate full surplus extraction: high allocation probabilities generate information rents for higher types, while lower allocation probabilities entail efficiency losses. Thus, despite the revenue gains illustrated in Example~1, the stop-or-go restriction limits extraction even with unbounded depth.  This contrasts with our full-surplus construction, where richer branching structures can drive recursive values arbitrarily close to zero. See \hyperref[oa:stopgo]{Online Appendix~\RN{2}.9}
for the proof and the revenue implication.

Our results show that restrictions on either the depth or the structure of uncertainty resolution can substantially limit surplus extraction, even though extraction is robust to considerable variation in preferences.  We thus identify two features of mechanisms whose effects on buyer behavior warrant particular attention. We view this as a first step toward understanding what the designer can achieve when she is reluctant to rely on sophisticated behavior in complex settings. Determining which specific restrictions are appropriate in practice ultimately requires models of how different features of mechanisms affect buyers' comprehension and their ability to anticipate future choices. Developing such models is beyond the scope of this paper, but our tractable framework provides a foundation for further research in this direction.

\appendix

\section{Appendix: CRA Utility Functions} \label{appendix_CRA}
{
\setlength{\abovedisplayskip}{5pt}
\setlength{\belowdisplayskip}{5pt}
\setlength{\abovedisplayshortskip}{3pt}
\setlength{\belowdisplayshortskip}{3pt}
\setlength{\jot}{3pt}
For completeness, we present the characterization of risk-averse
CRA preferences following \citet{Safra1998} in this appendix.

Before stating the axioms, it is useful to formally associate compound lotteries with random variables defined on an explicitly specified probability space $(\Omega,\mathcal{F},\mathbb{P})$. We denote by $\omega=(\theta,r^1,r^2,\ldots)\in \Omega=\Theta\times [0,1]^\infty$ a realization of the buyer's type and a sequence of random numbers, in which $(r^k)_{k\geq 1}$ are i.i.d.\ $\mathrm{U}[0,1]$ and independent of $\theta$, capturing randomness realized at stage $k$ of the mechanism. Let $\mathcal{F}$ be the product $\sigma$-algebra and $\mathbb{P}$ be the corresponding probability measure on $\Omega$. Denote by $\Xi(X)$ the set of random variables on $(\Omega,\mathcal{F},\mathbb{P})$ that take values in $X$, and by $\Xi^K(X)$   the subset of $\Xi(X)$ in which random variables depend only on $(r^1,\ldots,r^K)$. Let $\xi$, $\xi^K$, and $\eta$ denote generic elements of $\Xi^1(X), \Xi^K(X)$, and $\Xi(X)$, respectively. Each $K$-stage lottery $l^K\in \mathcal{L}^K(X)$ can be represented by a random variable $\xi^K\in \Xi^K(X)$.\footnote{Formally, there exists a measurable map $g_{l^K}:[0,1]^K\rightarrow X$ such that $\xi^K(\theta,r^1,r^2,\ldots) = g_{l^K}(r^1,\ldots,r^K)$. When $K=1$, $\xi=\xi^1$ is  simply an $X$-valued random variable with law $l\in \mathcal{L}(X)$. For $K\geq2$, fixing $r^1$ gives a random variable in the
remaining draws that induces a $(K-1)$-stage continuation
lottery. The distribution of this continuation lottery
over $r^1$ is $l^K$.} In this case, we say $l^K$ is induced by $\xi^K$ and denote $l^K=l_{\xi^K}$.

We maintain the assumption that $U$ is continuous and strictly monotone with respect to first-order stochastic
dominance. Risk-averse CRA preferences are characterized by the following three axioms.

\medskip

\noindent\textbf{A1 (Cash Invariance).} For any $\xi\in\Xi^1(Z)$ and any   $b\in\mathbb{R}$ such that $\xi+b\in\Xi^1(Z)$,
\[
U(\xi+b)=U(\xi)+b.
\]

\noindent\textbf{A2 (Positive Homogeneity).} For any $\xi\in\Xi^1(Z)$ and any   $\lambda\geq 0$ such that $\lambda \xi\in\Xi^1(Z)$,
\[
U(\lambda \xi)=\lambda U(\xi).
\]

\noindent\textbf{A3 (Diversification).} For any $\xi,\xi'\in\Xi^1(Z)$ such that $U(\xi)=U(\xi')$ and for any $\lambda\in[0,1]$,
\[
U(\lambda \xi+(1-\lambda)\xi')\geq U(\xi).
\]

Under expected utility, A1 and A2 together force risk neutrality. The situation changes completely in the non-expected utility framework, where a large and interesting class of utility functionals satisfies these axioms.

\begin{proposition}[\citealp{Safra1998}]
\label{Representation}
The following two conditions are equivalent:
\begin{enumerate}
    \item $U$ satisfies Axioms A1--A3.

    \item There exists a compact set $\Phi$ of strictly increasing, convex, and onto functions $\phi:[0,1]\to[0,1]$ such that, for every payoff lottery $l\in \mathcal{L}(Z)$ with distribution function $F_l$,
    \begin{equation*}
        U(l)=-\bar{\tau}+\min_{\phi\in\Phi}\int_{-\bar{\tau}}^{1+\bar{\tau}}\phi\bigl(1-F_l(t)\bigr)\,dt.
    \end{equation*}
\end{enumerate}
\end{proposition}
}

\section{Appendix: Proofs for Main Results}\label{appendix_proof}
{
\setlength{\abovedisplayskip}{5pt}
\setlength{\belowdisplayskip}{5pt}
\setlength{\abovedisplayshortskip}{3pt}
\setlength{\belowdisplayshortskip}{3pt}
\setlength{\jot}{3pt}

\begin{proof}[Proof of Proposition~\ref{prop:Rimplementability}]
\textit{(Necessity.)}
Fix any incentive-compatible  single-report direct  mechanism that implements $(Q,V)$. 
Let $T(\theta')$ denote the transfer lottery following report
$\theta'$. The utility of a type-$\theta$ buyer from reporting
$\theta'$ is
\[
V(\theta,\theta')=\mathcal U^R\big(\theta Q(\theta')-T(\theta')\big),
\qquad V(\theta)=V(\theta,\theta).
\]

Since the mechanism is incentive compatible, for every
$\theta,\theta'\in\Theta$,
\[
V(\theta)\geq V(\theta,\theta')
=
\mathcal U^R\bigl(\theta'Q(\theta')-T(\theta')
+(\theta-\theta')Q(\theta')\bigr).
\]

\noindent CRA implies superadditivity of $U$, which extends to $\mathcal{U}^{R}$
by induction: halve the continuation certainty equivalents so their
sum lies in $Z$, apply monotonicity and superadditivity, then rescale
by homogeneity. The preceding incentive inequality therefore gives
\begin{equation}
V(\theta)\ge V(\theta')+
\mathcal U^R\!\big((\theta-\theta')Q(\theta')\big).
\label{eq:pairwiseIC}
\end{equation}

For $\theta>\theta'$, applying \eqref{eq:pairwiseIC} in both
directions and using positive homogeneity of $\mathcal U^R$ yields
\[
(\theta-\theta')\underline m(\theta')
\leq V(\theta)-V(\theta')
\leq (\theta-\theta')\overline m(\theta).
\]
This establishes condition (ii), which immediately implies
condition (i).

\medskip
\noindent
\textit{(Sufficiency.)}
Suppose that the pair $(Q,V)$ satisfies conditions (i) and (ii).
By condition (ii) and the restriction on $V(0)$,
\[
\theta-\bar\tau\leq V(0)\leq V(\theta)
\leq V(0)+\theta\leq\bar\tau.
\]
We establish sufficiency under the weaker restriction
$\theta-\bar\tau\leq V(\theta)\leq\bar\tau$ for every $\theta$.

Define the transfer rule by
$T(\theta',\boldsymbol r):=\theta'Q(\theta',\boldsymbol r)-V(\theta')$.
Thus, if a type-$\theta'$ agent reports truthfully, his ex-post payoff is
\[
\theta'Q(\theta')-T(\theta')=V(\theta'),
\]
which is constant across realizations of random draws. Hence this is a full-insurance
mechanism that gives type $\theta$ utility $V(\theta)$ under
truthful reporting. The payoff bounds ensure that all transfers lie in
$[-\bar\tau,\bar\tau]$. 

Now consider a type-$\theta$ agent who deviates to $\theta'$.
His compound payoff lottery is
$\theta Q(\theta')-T(\theta')=V(\theta')+(\theta-\theta')Q(\theta')$.
By cash invariance and positive homogeneity of $\mathcal U^R$ (inherited from $U$ by induction),
\[
V(\theta,\theta')=\mathcal U^R\!\big(V(\theta')+(\theta-\theta')Q(\theta')\big)=
\begin{cases}
V(\theta')+(\theta-\theta')\underline m(\theta'),
& \theta>\theta',\\
V(\theta')-(\theta'-\theta)\overline m(\theta'),
& \theta<\theta'.
\end{cases}
\]
By condition (ii), both expressions are bounded above by $V(\theta)$.
Hence the constructed full-insurance mechanism is incentive
compatible and implements $(Q,V)$.
\end{proof}
\medskip

\begin{proof}[Proof of Theorem~\ref{thm:generalimplementability}]
The case $K=1$ follows from Proposition~\ref{prop:Rimplementability}. We prove the case $K\geq 2$.

\noindent \textbf{Step 1: Construct the mechanism.}
Fix any pair $(Q,V)$ satisfying the conditions of the theorem.
By condition (ii), $V(0)\leq V(\theta)\leq V(0)+\theta$
for every $\theta$.

We first define the continuation truthful payoff $V(s\mid h^{k-1})$
for every history $h^{k-1}$, $k=2,\ldots,K$, and every $s\in[0,1]$.
This will be the payoff guaranteed to type $s$ if he reports
truthfully from stage $k$ onward. We proceed by induction on the
number of report revisions; we say that a revision occurs at stage
$i\geq 2$ if $\hat\theta^i\neq\hat\theta^{i-1}$.

For histories without report revisions, define
\[
V(s\mid h^{k-1})
=
\mathcal U^R\left(
V(\hat\theta^1)
+(s-\hat\theta^1)Q(\hat\theta^1)
\;\middle|\;h^{k-1}
\right).
\]
Suppose continuation payoffs have been defined at all histories
with at most $j\geq 0$ report revisions. Take any history $h^{k-1}$
with exactly $j$ revisions and choose a stage
$i\in\{2,\ldots,k-1\}$ such that reports at stages
$i-1,\ldots,k-1$ are identical. Replace reports $i,\ldots,k-1$
by a new report $\hat\theta^i\ne\hat\theta^{i-1}$, keeping all
random draws unchanged. Denote the resulting history by
$\tilde h^{k-1}$ and define
\[
V(s\mid\tilde h^{k-1})=
\begin{cases}
V\left(\tfrac{\hat\theta^{i-1}}{\hat\theta^i}s\mid h^{k-1}\right)
+\tfrac{s}{\hat\theta^i}
\left[V(\hat\theta^i\mid h^{i-1})-V(\hat\theta^{i-1}\mid h^{i-1})\right],
& \hat\theta^i>\hat\theta^{i-1},\\[4pt]
V\left(1-\tfrac{1-\hat\theta^{i-1}}{1-\hat\theta^i}(1-s)\mid h^{k-1}\right)
+\tfrac{1-s}{1-\hat\theta^i}
\left[V(\hat\theta^i\mid h^{i-1})-V(\hat\theta^{i-1}\mid h^{i-1})\right],
& \hat\theta^i<\hat\theta^{i-1}.
\end{cases}
\]
Every history with $j+1$ revisions
is obtained uniquely in this way by taking $i$ to be
the stage of its last revision. Thus, induction defines
$V(s\mid h^{k-1})$ at every history.

Induction on report revisions shows that $V(s\mid h^{k-1})$
is linear on either side of $\hat\theta^{k-1}$, with slopes
in $[0,1]$ and the left slope weakly greater than the right slope.
For histories without revisions, this follows from the properties
of $\mathcal U^R$.  In either case of the above displayed equation, let $a$ and $b$ denote
the coefficients of $s$ in the first argument of $V$ and in
the added term, respectively. Since $a\in[0,1]$ and, by induction,
$b\in[0,1-a]$, the transformation $m\mapsto am+b$ preserves
both the slope bounds and their ordering.

We use $U(\cdot\mid h^{k-1})$ to denote the utility of the
single-stage lottery induced by $r^k$, holding the preceding
history and the stage-$k$ report fixed.  For $2\leq k<K$, the same induction also establishes
\begin{align}
U(V(s\mid h^k)\mid h^{k-1})
&=V(s\mid h^{k-1}),
\quad \text{if }\hat\theta^k=\hat\theta^{k-1},
\label{eq:continuation-evaluation}\\
V(\hat\theta^k\mid h^k)
&=V(\hat\theta^k\mid h^{k-1}),
\quad \text{for every }\hat\theta^k\text{ and }r^k.
\label{eq:payoff-preservation}
\end{align}
The first identity follows from recursive evaluation and cash
invariance. The second follows by substituting $s=\hat\theta^k$
into the definition of $V$.

We next define the allocation rule
$P(\hat{\boldsymbol\theta},\boldsymbol r)$
by induction on the number of report revisions among
the first $K-1$ stages. The rule is independent of the last-stage report.

If no revision occurs, set $P(\hat{\boldsymbol\theta},\boldsymbol r)
=Q(\hat\theta^1,\boldsymbol r)$.  Suppose $P$ has been defined at all histories $h^{K-1}$
with at most $j$ report revisions. Take any such history
with exactly $j$ revisions and construct $\tilde h^{K-1}$
by adding one revision as in the construction of $V$. We define $P$ by first specifying its conditional allocation probabilities:
\[
\mathbb E[P\mid\tilde h^{K-1}]=
\begin{cases}
\tfrac{\hat\theta^{i-1}}{\hat\theta^i}
\mathbb E[P\mid h^{K-1}]
+\tfrac{V(\hat\theta^i\mid h^{i-1})-V(\hat\theta^{i-1}\mid h^{i-1})}{\hat\theta^i},
& \hat\theta^i>\hat\theta^{i-1},\\[6pt]
\tfrac{1-\hat\theta^{i-1}}{1-\hat\theta^i}
\mathbb E[P\mid h^{K-1}]
+\tfrac{V(\hat\theta^{i-1}\mid h^{i-1})-V(\hat\theta^i\mid h^{i-1})}{1-\hat\theta^i},
& \hat\theta^i<\hat\theta^{i-1}.
\end{cases}
\]
Here, expectations are taken over the final uniform draw $r^K$,
holding the preceding history fixed. By the slope bounds on $V$
established above, both prescribed probabilities lie in $[0,1]$.
At history $\tilde h^{K-1}$, set
$P(\hat{\boldsymbol\theta},\boldsymbol r)
=\mathbf{1}\{r^K\leq\mathbb E[P\mid\tilde h^{K-1}]\}$,
using the prescribed probability. Thus, induction defines $P$
at every history.

Finally, define the transfer rule by
\[
B(\hat{\boldsymbol\theta},\boldsymbol r)
=\hat\theta^K P(\hat{\boldsymbol\theta},\boldsymbol r)
-V(\hat\theta^K\mid h^{K-1}).
\]
By construction, all transfers lie in
$[-1-V(0),1-V(0)]\subseteq[-\bar\tau,\bar\tau]$. We formally verify this in \hyperref[oa:transfers]{Online Appendix~\RN{2}.3}. By construction, the mechanism delivers $(Q,V)$ with full insurance,
provided that it is incentive compatible. It remains to verify IC.

\medskip
\noindent\textbf{Step 2: Verify IC.} We proceed by backward induction.

\emph{Stage $K$.}
We verify the payoff bounds in condition (ii) of
Proposition~\ref{prop:Rimplementability} by induction
on report revisions. For histories without revisions, $P(\hat{\boldsymbol\theta},\boldsymbol r)
=Q(\hat\theta^1,\boldsymbol r)$,
and cash invariance and positive homogeneity imply that
$V(s\mid h^{K-1})$ has right and left slopes
$U(P\mid h^{K-1})$ and $-U(-P\mid h^{K-1})$,
respectively. By the slope ordering established above,
the required inequalities hold.
Suppose they hold at $h^{K-1}$, and construct
$\tilde h^{K-1}$ as before.
Suppose the added revision is upward, $\hat\theta^i>\hat\theta^{i-1}$.
Then, for any $s>s'$, we have
\[
\begin{aligned}
U(P\mid\tilde h^{K-1})
&\leq \tfrac{\hat\theta^{i-1}}{\hat\theta^i}U(P\mid h^{K-1})
+\tfrac{V(\hat\theta^i\mid h^{i-1})-V(\hat\theta^{i-1}\mid h^{i-1})}{\hat\theta^i}\\
&\leq \tfrac{V(s\mid\tilde h^{K-1})-V(s'\mid\tilde h^{K-1})}{s-s'}\\
&\leq \tfrac{\hat\theta^{i-1}}{\hat\theta^i}[-U(-P\mid h^{K-1})]
+\tfrac{V(\hat\theta^i\mid h^{i-1})-V(\hat\theta^{i-1}\mid h^{i-1})}{\hat\theta^i}
\leq -U(-P\mid\tilde h^{K-1}).
\end{aligned}
\]
The outer inequalities follow from cash invariance, positive
homogeneity, and risk aversion: the new binary
lottery following $\tilde h^{K-1}$ is a mean-preserving spread of the corresponding affine
transformation of the previous lottery following $h^{K-1}$, whose support lies in $[0,1]$.
The middle inequalities follow from the definition of $V$ and
the induction hypothesis. The downward case follows from the same argument. Hence, truthful reporting is optimal at stage $K$.

\emph{Stages $2\leq k<K$.}
Suppose truthful reporting is optimal from stage $k+1$
onward. Fix any history $h^{k-1}$ and a type $s$.
By \eqref{eq:payoff-preservation}, reporting truthfully
at stage $k$ guarantees $V(s\mid h^{k-1})$. Since truthful continuation provides full insurance,
following any stage-$k$ report, the buyer evaluates the single-stage lottery $V(s\mid h^k)$.

Consider an upward revision
$\hat\theta^k>\hat\theta^{k-1}$.
The definition of $V$, cash invariance, and
\eqref{eq:continuation-evaluation} give
\[
U(V(s\mid h^k)\mid h^{k-1})
=V\left(\tfrac{\hat\theta^{k-1}}{\hat\theta^k}s
\mid h^{k-1}\right)
+\tfrac{s}{\hat\theta^k}
[V(\hat\theta^k\mid h^{k-1})
-V(\hat\theta^{k-1}\mid h^{k-1})]
\leq V(s\mid h^{k-1}).
\]
Indeed, by piecewise linearity, the expression on the
right of the equality equals $V(s\mid h^{k-1})$
for $s\geq\hat\theta^k$. On $[0,\hat\theta^k]$,
it is linear in $s$ and agrees with
$V(s\mid h^{k-1})$ at both endpoints.
The inequality therefore follows from the ordering
of the slopes established above.

For a downward revision, the same argument applies
on $[\hat\theta^k,1]$, with equality for
$s\leq\hat\theta^k$.
An unchanged report gives equality by
\eqref{eq:continuation-evaluation}.
Thus, no deviation is profitable, and backward
induction establishes IC at stages $2,\ldots,K$.

\emph{Stage $1$.}
After an initial report $\hat\theta^1$, truthful
continuation gives
\[
U(V(\theta\mid h^1))
=\mathcal U^R\left(V(\hat\theta^1)
+(\theta-\hat\theta^1)Q(\hat\theta^1)\right)
\leq V(\theta).
\]
The equality follows from the initial definition of $V$
and recursive evaluation; the inequality follows from cash
invariance, positive homogeneity, and condition (ii). Truthful reporting yields $V(\theta)$ for sure. Hence the mechanism is IC and implements $(Q,V)$.
\end{proof}
\medskip

\begin{proof}[Proof of Proposition~\ref{prop:virtual_QV}]
Fix any $(q,V)$ satisfying the conditions of the proposition
and fix $\varepsilon>0$. We first construct an IC full-insurance mechanism using the construction from the proof of Theorem~\ref{thm:generalimplementability}
and then modify its continuation rules to ensure stage-wise IR.

\noindent \textbf{Step 1: IC implementation.}
Choose $0<\eta<\min\{1/4,\varepsilon/3\}$.
By Lemma~\ref{lem:small-ur}, we can construct a $(K-1)$-stage
allocation lottery $l^{K-1}$ satisfying
\[
|l^{K-1}|=1-2\eta,\qquad
\mathcal U^R(l^{K-1})<\eta,\qquad
-\mathcal U^R(-l^{K-1})>1-\eta,
\]
with final-stage conditional allocation probabilities in
$[\eta,1-\eta]$. This is obtained by applying the lemma with
reduced probability $\frac{1-3\eta}{1-2\eta}$ and approximation
error $\eta-g(\eta)$, and replacing terminal outcomes $0$ and $1$
with single-stage allocation lotteries with probabilities
$\eta$ and $1-\eta$, respectively.
By cash invariance, $1-l^{K-1}$ satisfies the same utility bounds.
For each $\theta$, let $Q_\varepsilon(\theta)$ select $l^{K-1}$
with probability $q(\theta)$ and $1-l^{K-1}$ otherwise
at the first stage.
By construction,
\[
|Q_\varepsilon(\theta)|=2\eta+(1-4\eta)q(\theta),
\qquad
\bigl\|\,|Q_\varepsilon|-q\,\bigr\|_\infty
\leq2\eta<\varepsilon.
\]
Moreover, recursive evaluation implies
\[
\mathcal U^R(Q_\varepsilon(\theta))<\eta,
\qquad
-\mathcal U^R(-Q_\varepsilon(\theta))>1-\eta.
\]

Define
\[
V_\eta(\theta)=\eta+(1-3\eta)V(\theta)+\eta\theta.
\]
Since $0\leq V(\theta)\leq\theta$,
\[
\eta\leq V_\eta(\theta)\leq\eta+(1-2\eta)\theta,
\qquad
\|V_\eta-V\|_\infty\leq2\eta <\varepsilon.
\]
Moreover, for every $\theta>\theta'$,
\[
\eta(\theta-\theta')
\leq V_\eta(\theta)-V_\eta(\theta')
\leq(1-2\eta)(\theta-\theta').
\]

By the above bounds and $V_\eta(0)=\eta$, the pair
$(Q_\varepsilon,V_\eta-\eta)$ satisfies the conditions of
Theorem~\ref{thm:generalimplementability}.
Applying the construction in its proof and reducing all transfers
by $\eta$ yields an IC $K$-stage full-insurance mechanism $(P,B)$
implementing $(Q_\varepsilon,V_\eta)$ for every information
preference extending $U$. The transfer adjustment preserves IC
by full insurance and cash invariance of $U$.

\medskip

\noindent\textbf{Step 2: Modification to ensure stage-wise IR.}
We now modify the construction in Step 1 where necessary
to also ensure stage-wise IR.

Fix any initial report $\hat\theta^1$ and let
$C=\hat\theta^1-V_\eta(\hat\theta^1)$.
If $C\leq0$, we retain the construction from Step 1.
Otherwise, we treat all reports below $C$ at stages $2,\ldots,K$
as if the buyer had reported $C$. Using these adjusted reports
to define histories and report revisions, we modify the continuation rules as follows.

\emph{Continuation payoffs.}
For $s\in[C,1]$, define $V(s\mid h^{k-1})$ by the same
induction on report revisions as in the proof of
Theorem~\ref{thm:generalimplementability}, using
$Q_\varepsilon$ and $V_\eta$ in place of $Q$ and $V$.
The only change is that an upward revision
$\hat\theta^i>\hat\theta^{i-1}$ now preserves the continuation
payoff at $C$ rather than at type $0$:
\[
V(s\mid\tilde h^{k-1})
=
V\left(C+\tfrac{\hat\theta^{i-1}-C}{\hat\theta^i-C}
(s-C)\mid h^{k-1}\right)
+\tfrac{s-C}{\hat\theta^i-C}
\left[V(\hat\theta^i\mid h^{i-1})
-V(\hat\theta^{i-1}\mid h^{i-1})\right].
\]

For $s\in[0,C)$, set $V(s\mid h^{k-1})=V(C\mid h^{k-1})$ at every history.

\emph{Allocation.}
Set $P=0$ whenever $\hat\theta^K\leq C$.
For $\hat\theta^K>C$, retain the no-revision rule
$P=Q_\varepsilon(\hat\theta^1,\boldsymbol r)$
and the downward probability update from the proof of
Theorem~\ref{thm:generalimplementability}.
For an upward revision $\hat\theta^i>\hat\theta^{i-1}$, define
\[
\mathbb E[P\mid\tilde h^{K-1},\hat\theta^K]
=\tfrac{\hat\theta^{i-1}-C}{\hat\theta^i-C}
\mathbb E[P\mid h^{K-1},\hat\theta^K]
+\tfrac{V(\hat\theta^i\mid h^{i-1})
-V(\hat\theta^{i-1}\mid h^{i-1})}{\hat\theta^i-C}.
\]
Expectations are taken over $r^K$, holding the preceding history
and final report fixed. The prescribed probabilities do not depend
on the final report above $C$. As in the proof of
Theorem~\ref{thm:generalimplementability}, the payoff recursions
preserve slopes in $[0,1]$, so both updates give probabilities
in $[0,1]$. At histories with revisions and $\hat\theta^K>C$, set
$P(\hat{\boldsymbol\theta},\boldsymbol r)
=\mathbf{1}\{r^K\leq\mathbb E[P\mid h^{K-1},\hat\theta^K]\}$.

\emph{Transfers.}
Define
\[
B(\hat{\boldsymbol\theta},\boldsymbol r)
=
\hat\theta^K P(\hat{\boldsymbol\theta},\boldsymbol r)
-
V(\hat\theta^K\mid h^{K-1}).
\]
By construction, all transfers are bounded in $[-1,1]$.
We provide a formal verification in
\hyperref[oa:transfers]{Online Appendix~\RN{2}.3}.

\noindent\textbf{Step 3: Verify stage-wise IR and IC.}

\emph{Stage-wise IR.} We first show that $V(s\mid h^{k-1})\geq0$ at every history.
For $C>0$, an upward revision preserves the payoff at $C$,
while a downward revision makes it a convex combination of
$V(C\mid h^{k-1})$ and $V(C\mid h^{i-1})$.
This follows from the revision formulas, piecewise linearity,
and payoff preservation along unchanged reports.
Since the payoff at $C$ is nonnegative without revisions and
$V$ is nondecreasing, induction establishes nonnegativity
at every history. The same argument applies at type $0$
when $C\leq0$.

As in the proof of Theorem~\ref{thm:generalimplementability},
truthful reporting preserves the continuation payoff for every
realization of the random draw, including for types below $C$
by pooling. Together with the transfer rule, this ensures that
truthful continuation delivers the prescribed payoff with certainty.
Since truthful reporting at stage 1 yields $V_\eta(\theta)\geq0$,
stage-wise IR and full insurance hold.

\emph{Stage-wise IC: Stage $K$.}  
For $C\leq0$, IC follows from Step 1. For $C>0$, by essentially the same argument as in the final-stage IC
verification in the proof of Theorem~\ref{thm:generalimplementability},
we can establish the payoff bounds in condition (ii) of
Proposition~\ref{prop:Rimplementability} for types above $C$,
and hence IC among these types. By continuity of $V(\cdot\mid h^{K-1})$, the upper payoff bound also holds when the lower type is $C$.

Reports at or below $C$ yield the sure payoff $V(C\mid h^{K-1})$.
Since $V$ is nondecreasing, a type above $C$ cannot gain by such
a report. A type $s\leq C$ reporting $\hat\theta^K>C$
obtains
\[
V(\hat\theta^K\mid h^{K-1})
+(s-\hat\theta^K)[-U(-P\mid h^{K-1})]
\leq V(C\mid h^{K-1}),
\]
where the inequality follows from $s\leq C$ and the upper
payoff bound. Hence truthful reporting is optimal at stage $K$.

\emph{Stages $2\leq k<K$.}
For $C\leq0$, IC follows from Step 1.
For $C>0$, suppose truthful reporting is optimal from stage $k+1$
onward. Since \eqref{eq:continuation-evaluation} remains valid
for the adjusted reports, the IC argument in the proof of
Theorem~\ref{thm:generalimplementability} applies on $[C,1]$,
with $C$ replacing $0$ in the upward-revision case.
Types below $C$ face the same reporting incentives as type $C$,
since their continuation payoffs coincide after every history.
Backward induction establishes IC at stages $2,\ldots,K$.

\emph{Stage $1$.}
Following any initial report $\hat\theta^1$, full insurance
and the definition of $V(\theta\mid h^1)$ imply that
truthful continuation gives deviation payoff
\[
\mathcal U^R\left(
[V_\eta(\hat\theta^1)
+(\theta-\hat\theta^1)Q_\varepsilon(\hat\theta^1)]_+
\right).
\]
If $\theta-\hat\theta^1+V_\eta(\hat\theta^1)\geq0$,
the positive-part operator has no effect and IC follows
from Step 1. Otherwise, the deviation payoff equals
\[
V_\eta(\hat\theta^1)[1+\mathcal U^R(-Q_\varepsilon(\hat\theta^1))]
<\eta\leq V_\eta(\theta),
\]
where the inequalities follow from the bounds in Step 1.
Thus, first-stage IC also holds.

The modification leaves the allocation rule and transfers
unchanged along truthful paths, so the approximation bounds
established in Step 1 remain valid.
\end{proof}
\medskip

\begin{proof}[Proof of Theorem~\ref{thm:fullsurplus}]
Fix $\varepsilon>0$, a reduced allocation rule $q$,
and target values $\bar R,\bar\Pi\geq0$ satisfying
$\bar R+\bar\Pi=S(q)$. Define
\[
V(\theta)=\frac{\bar\Pi}{\int_0^1 t\,dF(t)}\theta.
\]
Since $0\leq\bar\Pi\leq S(q)\leq\int_0^1 t\,dF(t)$,
$V$ satisfies the conditions of Proposition~\ref{prop:virtual_QV}.
Hence there exists a finite-stage full-insurance mechanism
satisfying stage-wise IC and IR, with transfers bounded in $[-1,1]$,
reduced allocation rule $q_\varepsilon$ and truthful payoff
function $V_\varepsilon$ such that
\[
\|q_\varepsilon-q\|_\infty<\varepsilon/3,
\qquad
\|V_\varepsilon-V\|_\infty<\varepsilon/3.
\]
Since $\int_0^1 V(\theta)\,dF(\theta)=\bar\Pi$, the buyer's
ex-ante utility $\Pi=\int_0^1 V_\varepsilon(\theta)\,dF(\theta)$
satisfies $|\Pi-\bar\Pi|<\varepsilon/3$.
By full insurance, the seller's expected revenue is
$R=S(q_\varepsilon)-\Pi$. Hence
\[
|R-\bar R|
\leq |S(q_\varepsilon)-S(q)|+|\Pi-\bar\Pi|
<2\varepsilon/3<\varepsilon.
\]
\end{proof}
\vspace{-2mm}
\begingroup
\singlespacing
\bibliographystyle{ecta}
\bibliography{references}
\endgroup

\newpage
\appendix
\begin{center}
    { \Large \bf Online Appendix}\\ \medskip
    {\large (For Online Publication Only)}
\end{center}

This is the online appendix to ``\textit{Mechanism Design Beyond Expected Utility: Dynamic (In)Consistency and Full Surplus Extraction}.'' It is organized as follows. Section \hyperref[OA_examples]{\RN{1}} presents  examples of CRA preferences.  Section~\hyperref[OA_proofs]{\RN{2}} contains omitted definitions, additional results, and supplementary proofs.

\subsection*{Online Appendix \RN{1}: Examples of CRA Preferences}\label{OA_examples}

 This section draws heavily on Appendix A of \citeAppendix{OA-Gershkov2022}. We include it here to keep the paper self-contained and to provide a convenient reference for the preference classes covered by our analysis.
Below we briefly discuss several preference classes that satisfy our axioms and are therefore encompassed by our framework. Let $l$ be a monetary payoff lottery supported on $[\underline{x},\bar{x}]$,  let $F_l$ denote its cdf,  and let $x$ denote the realized payoff under $l$.

\begin{enumerate}

\item Rank-dependent preferences with linear utility over outcomes in
\citeAppendix{OA-QUIGGIN1982323} and \citeAppendix{OA-yaari1987dual}:
\[
U(l)=\underline{x}+\int_{\underline{x}}^{\bar{x}} g\bigl(1-F_l(t)\bigr)\,dt,
\]
where $g:[0,1]\to[0,1]$ is a  continuous,  strictly increasing, convex probability weighting function satisfying $g(0)=0$ and $g(1)=1$. This is the singleton-$\Phi$ case of the risk-averse CRA representation.

For a binary lottery $l=(x_1,p;x_2,1-p)$ with $x_1>x_2$, we obtain
\[
U(l)=g(p)x_1+\bigl(1-g(p)\bigr)x_2 .
\]
\item Disappointment-averse preferences with linear utility over
outcomes in \citeAppendix{OA-gul1991}:\footnote{%
Note that this standard representation is only implicit because it uses the
simultaneously defined certainty equivalent. For an explicit representation, see \citeAppendix{OA-cerreia2020explicit}.} 
\begin{equation*}
U(l)=\frac{\alpha }{1+(1-\alpha )\beta }\mathbb{E}_l[x\mid x\geq CE(l)]
+\frac{\left( 1-\alpha \right) \left( 1+\beta \right) }{1+(1-\alpha )\beta }
\mathbb{E}_l[x\mid x<CE(l)] .
\end{equation*}%
where $CE(l)=U(l)$, $\alpha $ is
the probability that the outcome of the lottery is weakly above its certainty
equivalent, and $\beta $ is a parameter. With linear utility,
risk aversion corresponds to $\beta\geq0$
(\citeAppendix{OA-gul1991}, Theorem~3), with risk neutrality
at $\beta=0$. Betweenness implies quasi-concavity in
distributions, which together with risk aversion implies
diversification (Proposition~3, \citeAppendix{OA-dekel1989asset}). For binary
lotteries, Gul's functional form above is a special case of 
preferences in \citeAppendix{OA-yaari1987dual}: For a binary lottery $l=(x_1,p;x_2,1-p)$ with $x_1>x_2$, we obtain
\begin{equation*}
U(l)=g\left( p\right) x_{1}+\left( 1-g\left( p\right) \right) x_{2}
\end{equation*}%
where $g\left( p\right) =\frac{p}{1+(1-p)\beta }$ is convex in $p$, the
probability of outcome $x_{1}$.

\item Versions of the disappointment aversion theories due to   \citeAppendix{OA-loomes1986}, and \citeAppendix{OA-jia2001generalized} with linear utility over
outcomes: 
\begin{equation*}
U(l)=\mathbb{E}_l[x]+\left( e\,\mathbb{E}_l\left[ \max \left\{ x-\mathbb{E}_l[x],0\right\} \right]
+d\,\mathbb{E}_l\left[ \min \left\{ x-\mathbb{E}_l[x],0\right\} \right] \right).
\end{equation*}%
where $e,d>0$ and $0<d-e\leq1$. The latter restriction
ensures risk aversion and strict monotonicity with respect to FOSD. We can rewrite the above as:\begin{equation*}
U(l)=\mathbb{E}_l[x]+(e-d)\mathbb{E}_l\left[ \max \left\{ x-\mathbb{E}_l[x],0\right\} \right].
\end{equation*}%
Superadditivity follows from Theorem~3 in \citeAppendix{OA-rockafellar2006generalized}. For a binary lottery $l=(x_1,p;x_2,1-p)$ with $x_1>x_2$, we obtain
\begin{equation*}
U(l)=g\left( p\right) x_{1}+\left( 1-g\left( p\right) \right) x_{2}
\end{equation*}%
where $g(p)=p(1+e-d)+(d-e)p^2$ is strictly increasing
and convex in $p$. Hence, for binary lotteries, this
is also a special case of Yaari's dual utility.

\item Modified Mean-Variance preferences \citepAppendix{OA-blavatskyy2010modifying}
with linear utility over outcomes:%
\begin{equation*}
U(l)=\mathbb{E}_l[x]-\frac{1}{2}r\mathbb{E}_l\left[ |x-\mathbb{E}_l[x]| \right]. 
\end{equation*}%
where $r\in \lbrack 0,1]$. The modification relative to the standard
mean-variance preferences is needed in order to ensure monotonicity \ (i.e.,
consistency with FOSD). Superadditivity follows from Theorem~3 in
\citeAppendix{OA-rockafellar2006generalized}. For a binary lottery $l=(x_1,p;x_2,1-p)$ with $x_1>x_2$, this functional form is again a special case of Yaari's
preferences: 
\begin{equation*}
U(l)=g(p)x_{1}+[1-g(p)]x_{2}
\end{equation*}%
where 
\begin{equation*}
g(p)=p-rp(1-p)
\end{equation*}%
is convex in $p$ for any $r>0$.
\end{enumerate}

\subsection*{Online Appendix \RN{2}: Additional Results and Proofs}\label{OA_proofs}
\subsubsection*{\RN{2}.1: Indirect Mechanisms and Implementation}\label{oa:indirect}

\textbf{Indirect Mechanisms:} Recall that a deterministic {outcome} is a pair $s=(\alpha,\tau)\in S$, where $\alpha\in\{0,1\}$ denotes the allocation of the object and $\tau\in[-\bar{\tau},\bar{\tau}]$ is the monetary transfer made by the buyer. The seller can commit to any (static or dynamic) randomized mechanism. Consider a $K$-stage mechanism.  At each stage $k$, the mechanism offers a menu $A^k\in \mathcal{A}^k$ to the buyer, where $\mathcal{A}^k$ denotes the collection of all possible menus.

The timeline  proceeds as follows. At stage $1$, the buyer selects an action $a^1$ from the menu $A^1$. The seller then employs a public randomization device to draw a random number $r^1 \in [0, 1]$ from a uniform distribution independently of $a^1$. At stage $2$, the buyer's  menu $A^2$ may depend on the action chosen in the previous stage, $a^1$, and the realization of $r^1$. This procedure repeats iteratively: at each stage $k$, following the buyer's choice of action $a^k$, the seller draws a new random number $r^k \in [0,1]$ independently from the uniform distribution. The menu at stage $k+1$ is determined by the history of actions and random draws up to stage $k$, denoted by $h^k \equiv (a^n, r^n)_{n=1}^k$. This process continues until the final stage $K$. We denote by $\mathcal{H}^k$ the set of all possible histories up to stage $k$. Let $\mathcal{H}^0=\{h^0\}$ with $h^0=\emptyset$.

Formally, a \textit{$K$-stage  mechanism} $\Lambda = ((\mathcal{M}^k)_{k=1}^K,\beta)$ consists of a sequence of {menu functions} $\mathcal{M}^k:\mathcal{H}^{k-1}\to \mathcal{A}^k$ for $k=1,...,K$, and an outcome function $\beta: \mathcal{H}^{K}\to S$.

The buyer's \textit{strategy} $\sigma = (\sigma^1, \dots, \sigma^K)$
specifies an action $a^k$ for each stage $k=1,\dots,K$, given his
type $\theta$, the history $h^{k-1}$, and the menu $A^k$. Formally,
\[
a^k = \sigma^k(\theta,h^{k-1},A^k)\in A^k.
\]
Throughout, we assume sufficient measurability of mechanisms and
strategies to ensure that all induced compound lotteries are well defined.

We restrict attention to pure strategies. This entails no loss for our main results: under the assumptions of Theorem~\ref{thm:fullsurplus},
pure strategies suffice to approximately implement any reduced
allocation rule and any feasible split of the associated surplus. The revelation principle we establish can also be readily extended  to allow for mixed strategies. 

We then formally define {implementation by an indirect mechanism}.
\begin{definition}
A social choice function $\rho:\Theta\to\Gamma(S)$ is \emph{implementable by an indirect mechanism} if there exist a finite $K$, a $K$-stage mechanism
\[
\Lambda=\bigl((\mathcal M^k)_{k=1}^K,\beta\bigr),
\]
and a pure strategy profile $\sigma^*=(\sigma^{*,1},\ldots,\sigma^{*,K})$ such that the following two conditions hold.

First, $\sigma^*$ is a subgame perfect Nash equilibrium of the intrapersonal game induced by $\Lambda$. That is, for every type $\theta\in\Theta$, every stage $k$, and every history $h^{k-1}\in\mathcal H^{k-1}$, the action
\[
\sigma^{*,k}(\theta,h^{k-1},\mathcal M^k(h^{k-1}))
\]
maximizes the stage-$k$ self's continuation utility, given the continuation strategies of future selves. Formally, if
\[
\gamma_{\Lambda,\sigma^*}(a\mid \theta,h^{k-1})\in\Gamma(S)
\]
denotes the continuation compound lottery over final outcomes induced by choosing action $a$ at history $h^{k-1}$ and by following $\sigma^*$ thereafter, then
\[
\mathcal U_\theta\!\left(
\gamma_{\Lambda,\sigma^*}
\bigl(\sigma^{*,k}(\theta,h^{k-1},\mathcal M^k(h^{k-1}))
\mid \theta,h^{k-1}\bigr)
\right)
\geq
\mathcal U_\theta\!\left(
\gamma_{\Lambda,\sigma^*}(a\mid \theta,h^{k-1})
\right)
\]
for every feasible action $a\in \mathcal M^k(h^{k-1})$, where
$\mathcal U_\theta(\gamma):=\mathcal U(\gamma_\theta)$ for every
$\gamma\in\Gamma(S)$.

Second, the equilibrium outcome induced by $\Lambda$ and $\sigma^*$ coincides with $\rho$. That is, for every type $\theta\in\Theta$,
\[
\gamma_{\Lambda,\sigma^*}(\theta)=\rho(\theta),
\]
where $\gamma_{\Lambda,\sigma^*}(\theta)$ is the compound lottery over $S$ generated by the history process
\[
a^k=\sigma^{*,k}(\theta,h^{k-1},\mathcal M^k(h^{k-1})),
\qquad
r^k\sim U[0,1],
\qquad
h^k=(h^{k-1},a^k,r^k),
\]
together with the terminal outcome rule $\beta:\mathcal H^K\to S$.
\end{definition}

\subsubsection*{\RN{2}.2: Proof of the Revelation Principle}\label{oa:revelation}

For convenience, we restate the revelation principle.

\medskip
\noindent\textbf{Proposition~\ref{prop:RP2}.}
\emph{If a social choice function $\rho$ is implementable by a $K$-stage mechanism, then there exists a $K$-stage direct mechanism $(P, B)$ that implements it.}

\begin{proof}[Proof of Proposition~\ref{prop:RP2}]
We formally prove the result for $K=2$. The more general case can be proved by induction. 

Suppose that the social choice function $\rho:\Theta\to\Gamma(S)$ is implemented by a two-stage indirect mechanism
\[
\Lambda=\bigl((\mathcal M^1,\mathcal M^2),\beta\bigr)
\]
under a pure-strategy SPNE $\sigma^*=(\sigma^{*,1},\sigma^{*,2})$.

Let $A^1=\mathcal M^1(h^0)$ denote the first-stage menu, where $h^0=\emptyset$. For any first-stage action $a^1\in A^1$ and first-stage random draw $r^1\in[0,1]$, let $h^1=(a^1,r^1)$ denote the induced first-stage history, and let $A^2(h^1)=\mathcal M^2(h^1)$ denote the second-stage menu following $h^1$. Write the terminal outcome rule as
\[
\beta(a^1,r^1,a^2,r^2)
=
\bigl(\alpha(a^1,r^1,a^2,r^2),
      \tau(a^1,r^1,a^2,r^2)\bigr)
\in S.
\]

We construct a two-stage direct mechanism $(P,B)$ that asks the buyer to report his type once in each stage. Let the stage-1 report be $\hat\theta^1$ and the stage-2 report be $\hat\theta^2$. The direct mechanism simulates the equilibrium actions that the corresponding reported types would have chosen in the original indirect mechanism.

First, after the stage-1 report $\hat\theta^1$, define the simulated first-stage action by $\tilde a^1(\hat\theta^1)
=\sigma^{*,1}(\hat\theta^1,h^0,A^1)$. The mechanism then draws $r^1\sim U[0,1]$ and forms the simulated indirect history
$\tilde h^1(\hat\theta^1,r^1)=\bigl(\tilde a^1(\hat\theta^1),r^1\bigr)$.
At stage 2, after the report $\hat\theta^2$, define the simulated second-stage action by
\[
\tilde a^2(\hat\theta^1,\hat\theta^2,r^1)
=
\sigma^{*,2}
\Bigl(
\hat\theta^2,
\tilde h^1(\hat\theta^1,r^1),
\mathcal M^2(\tilde h^1(\hat\theta^1,r^1))
\Bigr).
\]
After drawing $r^2\sim U[0,1]$, the direct mechanism implements the same terminal outcome that the indirect mechanism would have implemented under the simulated actions. Thus define
\[
P(\hat\theta^1,\hat\theta^2,r^1,r^2)
=
\alpha
\Bigl(
\tilde a^1(\hat\theta^1),
r^1,
\tilde a^2(\hat\theta^1,\hat\theta^2,r^1),
r^2
\Bigr),
\]
and
\[
B(\hat\theta^1,\hat\theta^2,r^1,r^2)
=
\tau
\Bigl(
\tilde a^1(\hat\theta^1),
r^1,
\tilde a^2(\hat\theta^1,\hat\theta^2,r^1),
r^2
\Bigr).
\]
Since $\beta$ maps every terminal indirect history into $S$, it follows immediately that
\[
P(\hat\theta^1,\hat\theta^2,r^1,r^2)\in\{0,1\},
\qquad
B(\hat\theta^1,\hat\theta^2,r^1,r^2)\in[-\bar\tau,\bar\tau],
\]
for every reporting profile and every realization of random draws. Hence the direct mechanism is feasible.

We then verify incentive compatibility by backward induction.\medskip

\noindent\textbf{Step 1: stage-2 incentive compatibility.}

Fix $\theta\in\Theta$, a first-stage report $\hat\theta^1\in\Theta$, and $r^1\in[0,1]$, and let $\tilde h^1=\tilde h^1(\hat\theta^1,r^1)$.
At this history, the second-stage menu in the indirect mechanism is
$\mathcal M^2(\tilde h^1)$. Since $\sigma^*$ is a SPNE,
\[
\sigma^{*,2}(\theta,\tilde h^1,\mathcal M^2(\tilde h^1))
\]
maximizes the type-$\theta$ second-stage self's continuation utility over all actions in
$\mathcal M^2(\tilde h^1)$.

In the direct mechanism, truthful reporting at stage 2 induces this action, while a report
$\theta'\in\Theta$ induces the feasible action
\[
\sigma^{*,2}(\theta',\tilde h^1,\mathcal M^2(\tilde h^1)).
\]
Therefore, for all $\theta,\theta'\in\Theta$,
\[
V(\theta\mid \hat\theta^1,r^1)
\geq
V(\theta,\theta'\mid \hat\theta^1,r^1).
\]
Hence stage-2 IC holds at every stage-2 history. 

\medskip

\noindent\textbf{Step 2: stage-1 incentive compatibility.}

Fix $\theta\in\Theta$. By Step 1, after every first-stage report and every realization of $r^1$, truthful reporting by the stage-2 self is optimal. Hence a stage-1 report $\hat\theta^1$ in the direct mechanism induces exactly the same continuation compound lottery as choosing the first-stage action $\sigma^{*,1}(\hat\theta^1,h^0,A^1)$ in the indirect mechanism and then following the equilibrium continuation strategy of future selves of true type $\theta$.

Since $\sigma^*$ is a SPNE, the type-$\theta$ first-stage self's equilibrium action $\sigma^{*,1}(\theta,h^0,A^1)$
maximizes continuation utility over all actions in $A^1$. In particular, it is weakly preferred to $\sigma^{*,1}(\theta',h^0,A^1)$ for any $\theta'\in\Theta$. Therefore,
\[
V(\theta)\geq V(\theta,\theta'),
\qquad
\forall \theta,\theta'\in\Theta.
\]
Thus stage-1 IC holds. 

\medskip

\noindent\textbf{Step 3: implementation of the same social choice function.}

If the buyer's type is $\theta$ and he reports truthfully in both stages, the direct mechanism simulates the equilibrium path of the indirect mechanism:
\[
\tilde a^1(\theta)=\sigma^{*,1}(\theta,h^0,A^1),
\]
and, after $r^1$,
\[
\tilde a^2(\theta,\theta,r^1)
=
\sigma^{*,2}
\Bigl(
\theta,
(\tilde a^1(\theta),r^1),
\mathcal M^2(\tilde a^1(\theta),r^1)
\Bigr).
\]
Thus, for every $(r^1,r^2)$, the direct mechanism implements exactly the terminal outcome that the indirect mechanism implements under $\sigma^*$. Hence the induced compound lottery over $S$ is identical.

Combining feasibility, stage-wise IC, and equality of the induced compound lotteries proves that the constructed two-stage direct mechanism implements $\rho$.

For arbitrary finite $K$, the same construction proceeds
recursively. Given a simulated history $\tilde h^{k-1}$,
a stage-$k$ report $\hat\theta^k$ induces the action
\[
\tilde a^k=
\sigma^{*,k}(\hat\theta^k,\tilde h^{k-1},
\mathcal M^k(\tilde h^{k-1})).
\]
The mechanism draws $r^k$ and updates the simulated
history to $\tilde h^k=(\tilde h^{k-1},\tilde a^k,r^k)$,
implementing $\beta(\tilde h^K)$ at the end.
Backward induction establishes stage-wise IC by the
same argument as above. Truthful reporting reproduces
the equilibrium compound lottery, and the construction
preserves the number of stages.\end{proof}

\subsubsection*{\RN{2}.3: Transfer Bounds}\label{oa:transfers}

In this part, we verify that the mechanism constructed in the
proof of Theorem~\ref{thm:generalimplementability} has transfers bounded
in $[-\bar\tau,\bar\tau]$, and that the mechanisms constructed in the
proofs of Proposition~\ref{prop:virtual_QV} and
Theorem~\ref{thm:fullsurplus} have transfers bounded in $[-1,1]$.

\noindent\textbf{Theorem \ref{thm:generalimplementability}.}
We show that all transfers lie in $[-1-V(0),1-V(0)]\subseteq[-\bar\tau,\bar\tau]$.
For $K=1$, this follows directly from the transfer rule in the proof
of Proposition~\ref{prop:Rimplementability} and
$V(0)\leq V(\theta)\leq V(0)+\theta$.
For $K\geq2$, recall that
\[
B=\hat\theta^K P-V(\hat\theta^K\mid h^{K-1}).
\]
We show that $V(1\mid h^{k-1})\in[V(0),V(0)+1]$
at every history.

For histories without revisions, monotonicity and
$V(0)\leq V(\hat\theta^1)\leq V(0)+\hat\theta^1$ imply
\[
V(0)\leq V(1\mid h^{k-1})
\leq V(\hat\theta^1)+1-\hat\theta^1\leq V(0)+1.
\]
A downward revision leaves this value unchanged.
For an upward revision at stage $i$, piecewise linearity and
\eqref{eq:payoff-preservation} imply that
$V(1\mid\tilde h^{k-1})$ is a convex combination of
$V(1\mid h^{k-1})$ and $V(1\mid h^{i-1})$, with weight
\[
\frac{\hat\theta^i-\hat\theta^{i-1}}
{\hat\theta^i(1-\hat\theta^{i-1})}
\in[0,1]
\]
on the latter. Thus, induction preserves
$V(1\mid h^{k-1})\in[V(0),V(0)+1]$.

By the slope bounds on $V$, we obtain
\[
s-1+V(0)\leq V(s\mid h^{k-1})\leq V(0)+1.
\]
Consequently, $P\in\{0,1\}$ and the transfer formula imply
\[
B\in[-1-V(0),1-V(0)]\subseteq[-\bar\tau,\bar\tau].
\]
In particular, when $V(0)=0$, all transfers lie in $[-1,1]$,
independently of $K$.

\medskip
\noindent\textbf{Proposition~\ref{prop:virtual_QV}.}
By construction in Step 1, all final-stage conditional allocation
probabilities of $Q_\varepsilon$ are bounded above by $1-\eta$.
By risk aversion and recursive evaluation, at histories without
revisions,
\[
\begin{aligned}
V(1\mid h^{k-1})
&=V_\eta(\hat\theta^1)
+(1-\hat\theta^1)
\mathcal U^R(Q_\varepsilon(\hat\theta^1)\mid h^{k-1})\\
&\leq\eta+(1-2\eta)\hat\theta^1
+(1-\hat\theta^1)(1-\eta)
\leq1.
\end{aligned}
\]

For $C\leq0$, the argument for
Theorem~\ref{thm:generalimplementability} preserves this bound.
For $C>0$, the same argument applies, except that the weight
on $V(1\mid h^{i-1})$ in the convex combination following
an upward revision is now
\[
\frac{(\hat\theta^i-\hat\theta^{i-1})(1-C)}
{(\hat\theta^i-C)(1-\hat\theta^{i-1})}
\in[0,1].
\]
Thus, $V(1\mid h^{k-1})\leq1$ at every history.
By stage-wise IR and monotonicity,
$0\leq V(s\mid h^{k-1})\leq1$.
The transfer rule therefore implies $-1\leq B\leq1$,
independently of $K$.

\medskip
\noindent\textbf{Theorem~\ref{thm:fullsurplus}.}
The transfer bound follows directly from
Proposition~\ref{prop:virtual_QV}.

\subsubsection*{\RN{2}.4: Proof of Lemma~\ref{lem:small-ur}}\label{oa:small-ur}
\begin{proof}
We consider three cases.

\textbf{Case 1: $p=1/2$.}
For each odd integer $n$, let $A_n$ be the
$n$-stage allocation lottery that allocates the object
if and only if heads are in the majority in $n$
independent fair coin tosses.
By symmetry, $|A_n|=1/2$.
As illustrated in Section~\ref{sect_full},
a head weakly improves the continuation of $A_n$
and weakly worsens that of $-A_n$.
Let $\operatorname{Bin}(n,r)$ denote a binomial
random variable with $n$ trials and success
probability $r$. Backward induction using the
binary-lottery representation gives
\[
\begin{aligned}
\mathcal U^R(A_n)
&=\Pr\left(\operatorname{Bin}(n,g(1/2))>n/2\right),\\
-\mathcal U^R(-A_n)
&=\Pr\left(\operatorname{Bin}(n,1-g(1/2))>n/2\right).
\end{aligned}
\]
Since $g(1/2)<1/2$, the law of large numbers implies
\[
\mathcal U^R(A_n)\longrightarrow0,
\qquad
-\mathcal U^R(-A_n)\longrightarrow1.
\]
Thus, both desired inequalities hold for sufficiently
large odd $n$.

\textbf{Case 2: $p>1/2$.}
Choose an integer $M$ such that $1-2^{-M}\geq p$.
By Case 1, choose a finite-stage allocation lottery
$A$ with $|A|=1/2$ and
\[
a:=\mathcal U^R(A)<\varepsilon/M,
\qquad
b:=-\mathcal U^R(-A)>1-\varepsilon.
\]
Set $L_1=A$. For $j=2,\ldots,M$, construct $L_j$
by replacing every nonallocation outcome of $A$
with an independent copy of $L_{j-1}$.
Then $|L_j|=1-2^{-j}$.

Writing $a_j=\mathcal U^R(L_j)$ and
$b_j=-\mathcal U^R(-L_j)$, recursive evaluation,
cash invariance, and positive homogeneity imply
\[
a_j=a+(1-a)a_{j-1},
\qquad
b_j=b+(1-b)b_{j-1}.
\]
Consequently,
\[
\begin{aligned}
\mathcal U^R(L_j)
&=1-(1-a)^j\leq ja<\varepsilon,\\
-\mathcal U^R(-L_j)
&=1-(1-b)^j\geq b>1-\varepsilon.
\end{aligned}
\]
Since $|L_1|=1/2<p\leq|L_M|$, an initial
binary randomization between $L_1$ and $L_M$,
with an appropriately chosen probability, yields
a compound lottery with reduced allocation
probability exactly $p$.
Both continuation lotteries satisfy the desired
utility bounds, so their mixture does as well.

\textbf{Case 3: $p<1/2$.}
By Case 2, there exists a finite-stage allocation
lottery $L$ with $|L|=1-p$ satisfying
$\mathcal U^R(L)<\varepsilon$ and
$-\mathcal U^R(-L)>1-\varepsilon$.
By cash invariance,
\[
\begin{aligned}
\mathcal U^R(1-L)
&=1+\mathcal U^R(-L)<\varepsilon,\\
-\mathcal U^R(-(1-L))
&=1-\mathcal U^R(L)>1-\varepsilon.
\end{aligned}
\]
Since $|1-L|=p$, the complement lottery
satisfies the desired conditions.

Note that all constructions use only binary randomization, and shorter branches can be extended by adding degenerate stages where necessary.
\end{proof}

\subsubsection*{\RN{2}.5: Winner-Pay Mechanisms}\label{oa:winnerpay}

The mechanisms used to establish full surplus extraction in Theorem~\ref{thm:fullsurplus} rely on full insurance, under which a buyer may receive compensation when the object is not allocated. Such transfers are uncommon in selling mechanisms.\footnote{One exception is premium auctions, in which some losing bidders receive compensation.}  We therefore consider \emph{winner-pay} mechanisms, in which transfers are nonnegative and occur only upon allocation. The following result shows that this restriction does not prevent the seller from  approximately extracting full surplus.

\begin{proposition}\label{prop:winnerpay}
Suppose $U$ exhibits risk-averse CRA with $g(p)<p$ for all $p\in(0,1)$, and $\mathcal U=\mathcal U^R$ extends $U$.   For every $\varepsilon>0$, there exist a finite $K$ and a $K$-stage winner-pay direct mechanism satisfying stage-wise IC and IR after every history, with reduced allocation rule $q_\varepsilon$, truthful payoff function $V_\varepsilon$, and expected revenue $R_\varepsilon$, such that
\[
\sup_{\theta\in\Theta}|q_\varepsilon(\theta)-1|<\varepsilon,\qquad
\sup_{\theta\in\Theta}V_\varepsilon(\theta)<\varepsilon,\qquad
R_\varepsilon>\int_0^1\theta\,dF(\theta)-\varepsilon.
\]
Moreover, transfers lie in $[0,1]$ and are zero whenever the object is not allocated.
\end{proposition}

The proposition follows as a special case of the construction
in the proof of Proposition~\ref{prop:fullsurplus_general} in
\hyperref[oa:general]{Online Appendix~\RN{2}.7}. Note that the construction also
works when $\bar\tau=1$, since it uses only transfers in $[0,1)$.

\subsubsection*{\RN{2}.6: Proofs for results in Section~\ref{sect:private}}\label{oa:private}

\begin{proof}[Proof of Proposition~\ref{pro:unknowng}]
Since $\mathbb U$ is finite, $U^*$ inherits continuity,
monotonicity, cash invariance, and positive homogeneity from
the individual $U_i$. Moreover, since every $U_i$ exhibits
risk aversion with respect to mean-preserving spreads, so does $U^*$.

We follow the construction in the proof of
Theorem~\ref{thm:generalimplementability}, replacing $U$ with
$U^*$ and $\mathcal U^R$ with $\mathcal U^{*,R}$.
The construction remains valid under the properties of $U^*$
established above and yields a full-insurance mechanism $(P,B)$
that induces $(Q,V)$ under truthful reporting and satisfies
the transfer bounds.

To verify IC under $U^*$, note that the sufficiency argument
of Proposition~\ref{prop:Rimplementability} for the case $K=1$
requires only cash invariance and positive homogeneity.
For $K\geq2$, the binary-lottery inequalities used in Step 2
of the proof of Theorem~\ref{thm:generalimplementability}
follow from cash invariance, positive homogeneity, and risk
aversion. Indeed, after each report revision, the new binary
allocation lottery is a mean-preserving spread of the
corresponding affine transformation of the previous
allocation lottery.
The remaining IC arguments rely only on cash invariance,
positive homogeneity, the ordering of the continuation-payoff
slopes, and the continuation-payoff identities, all of which
remain valid under $U^*$. Thus, the same backward-induction
argument establishes IC under $U^*$.

Finally, by full insurance, after every history, truthful
reporting yields a certain payoff, while any deviation induces
at most a single-stage lottery, given truthful reporting by
future selves. Since $U_i\leq U^*$ for every $U_i\in\mathbb U$,
the IC inequalities established under $U^*$ also hold for
every $U_i\in\mathbb U$ and every information preference
$\mathcal U_i$ extending $U_i$.
\end{proof}

\noindent\textbf{Full-surplus extraction with unknown risk preference.}

Suppose that $g_i(p)<p$ for every $i$ and $p\in(0,1)$. Although $U^*$ need not satisfy CRA, its evaluation
of binary lotteries takes the same form as under $U$,
with $g^*(p)=\max_{U_i\in\mathbb U}g_i(p)<p$
for every $p\in(0,1)$.
Since the construction in the proof of
Lemma~\ref{lem:small-ur} uses only binary randomization,
the same argument applies to $U^*$ with $g^*$ replacing $g$.

We follow the construction in the proof of
Proposition~\ref{prop:virtual_QV}, replacing $U$ with $U^*$
and $\mathcal U^R$ with $\mathcal U^{*,R}$.
The construction and the verification of stage-wise IC,
stage-wise IR, and the transfer bounds carry through using
the properties of $U^*$ established in the proof of
Proposition~\ref{pro:unknowng}.
By the same full-insurance argument, the resulting mechanism
satisfies stage-wise IC and IR for every $U_i\in\mathbb U$
and every information preference extending $U_i$. Hence, the conclusions of Proposition~\ref{prop:virtual_QV}
and Theorem~\ref{thm:fullsurplus} continue to hold without
knowing the buyer's exact risk preference.

\subsubsection*{\RN{2}.7: Proofs for results in Section~\ref{sect:generalpreference}}\label{oa:general}

Maintain the assumptions on $u$ in
Section~\ref{sect:generalpreference}.
Let $w(\theta)$ denote the type-$\theta$ buyer's willingness
to pay for the object, uniquely defined by
$u(\theta,1,w(\theta))=0$.
Under our assumptions, $w(\theta)\in[0,\bar\tau)$
and $w$ is strictly increasing. The next proposition shows that, under the recursive utility extension of $U$, full surplus extraction can be achieved
using winner-pay mechanisms, in which transfers are
nonnegative and occur only upon allocation. By full-surplus extraction, we mean that the
seller can achieve expected revenue arbitrarily close to $\int_0^1 w(\theta)\,dF(\theta)$.

\begin{proposition}\label{prop:fullsurplus_general}
Suppose $U$ satisfies biseparability with $\pi(p)<p$
for all $p\in(0,1)$, and $\mathcal U=\mathcal U^R$ extends $U$.
For any $\varepsilon>0$ and any reduced allocation rule
$q:\Theta\to[0,1]$, there exist a finite $K$ and a $K$-stage
winner-pay direct mechanism satisfying stage-wise IC and IR,
with reduced allocation rule $q_\varepsilon$, truthful utility
$V_\varepsilon$, and expected revenue $R$, such that
\[
\begin{gathered}
\sup_{\theta\in\Theta}|q_\varepsilon(\theta)-q(\theta)|
<\varepsilon,\qquad
\sup_{\theta\in\Theta}V_\varepsilon(\theta)<\varepsilon,\\
\left|R-\int_0^1 w(\theta)q(\theta)\,dF(\theta)\right|
<\varepsilon.
\end{gathered}
\]
Moreover, all transfers lie in $[0,w(1))$.
\end{proposition}

\begin{proof}[Proof of Proposition~\ref{prop:fullsurplus_general}]
By the maintained assumptions on $u$ and compactness, there
exist $\overline{D}\geq \underline{D}>0$ such that
\[
\underline{D}\leq u_\theta(\theta,1,\tau)\leq \overline{D},\quad
-u_\tau(\theta,1,\tau)\geq \underline{D},\quad
|u_{\theta\tau}(\theta,1,\tau)|\leq \overline{D}
\]
on $\Theta\times[0,w(1)]$.

\noindent\textbf{Step 1: Construct allocation lotteries.}
Fix $\delta\in(0,1/2)$ and $c>0$, to be chosen below,
and define
\[
q_\delta(z)=\delta+(1-2\delta)q(z).
\]
We show that there exists $b>0$ such that, for every
$z\in\Theta$, we can construct an allocation lottery $Q(z)$
with binary randomization at each stage satisfying
\[
|Q(z)|=q_\delta(z),\qquad
\underline m(z):=\mathcal U^R(Q(z))=be^{-c(1-z)}.
\]
Under biseparability, recursive utility is evaluated
in units of the deterministic utility index $u$:
at each binary chance node, continuation values
$v_H\geq v_L$ are aggregated as
$\pi(p)v_H+(1-\pi(p))v_L$, where $p$ is the probability
of the better continuation. Here, $\mathcal U^R(Q(z))$
denotes the recursive value when the terminal utility
indices are $1$ upon allocation and $0$ otherwise.
Thus, $\underline m(z)$ can be computed as under CRA,
with $\pi$ replacing $g$.

Since $\pi$ is continuous and $\pi(1)=1$, we can choose
$J$ such that $\pi(\delta^{1/J})>0$. Set
$b=\pi(\delta^{1/J})^J$. For each $p\in[\delta,1-\delta]$, consider a $J$-stage
lottery that allocates the object if and only if $J$
independent draws, each with success probability $p^{1/J}$,
are all successful. Its reduced allocation probability is
$p$ and its recursive value is $\pi(p^{1/J})^J\geq b$.

The construction establishing the first inequality in
Lemma~\ref{lem:small-ur} relies only on the binary-lottery
representation and thus applies here with $\pi$ replacing $g$.
There exists a finite-stage allocation lottery $l_{1-\delta}$
with binary randomization at each stage, $|l_{1-\delta}|=1-\delta$,
and $\mathcal U^R(l_{1-\delta})<be^{-c}$.
For each $p\in[\delta,1-\delta]$, selecting $l_{1-\delta}$
with probability $p/(1-\delta)$ and allocating nothing
otherwise yields a lottery with reduced allocation
probability $p$ and recursive value
\[
\pi\left(\frac{p}{1-\delta}\right)
\mathcal U^R(l_{1-\delta})<be^{-c}.
\]

For each report $z$, set $p=q_\delta(z)$ and construct
$Q(z)$ by randomizing between the two lotteries constructed
above. Both lotteries have reduced allocation probability $p$,
with the recursive value of the first weakly above
$be^{-c(1-z)}$ and that of the second strictly below it.
By continuity of $\pi$, the probability of selecting the
first lottery can be chosen to obtain
\[
|Q(z)|=q_\delta(z),\qquad
\underline m(z)=\mathcal U^R(Q(z))=be^{-c(1-z)}.
\]
Using the generalized inverse of $\pi$ ensures that
the mixing probability is a measurable function of $z$.
By adding degenerate stages where necessary, we ensure
that all $Q(z)$ have a common finite horizon $K\geq 2$.

\medskip
\noindent\textbf{Step 2: Construct winning payments.}
Define $t(z)$ by
\begin{equation}\label{eq:biseparable-price}
t'(z)=c\frac{u(z,1,t(z))}{-u_\tau(z,1,t(z))},
\qquad t(0)=w(0).
\end{equation}
Since $u$ is twice continuously differentiable and
$u_\tau<0$, the right-hand side is locally Lipschitz
in $t$, so a local solution exists. Along this solution,
\[
\frac{d}{dz}u(z,1,t(z))
=u_\theta(z,1,t(z))-cu(z,1,t(z)).
\]
Since $u(0,1,t(0))=0$, we obtain
\[
u(z,1,t(z))
=\int_0^z e^{-c(z-s)}u_\theta(s,1,t(s))\,ds
\in[0,\overline{D}/c].
\]
Thus $t'(z)\geq0$ and $t(z)\leq w(z)$.
The solution therefore remains in $[0,w(1)]$ and
extends to all $z\in\Theta$. Moreover, since
$u(z,1,t(z))>0$ for every $z>0$ and $w$ is strictly
increasing, $t(z)<w(1)$ for every $z\in\Theta$.

Since $u(z,1,w(z))=0$ and $-u_\tau\geq \underline{D}$,
\begin{equation}\label{eq:biseparable-price-bound}
0\leq w(z)-t(z)\leq\frac{\overline{D}}{\underline{D}c}.
\end{equation}

\medskip
\noindent\textbf{Step 3: Construct the mechanism and verify IC and IR.}
For any report profile $\hat{\boldsymbol{\theta}}$ and
realizations $\boldsymbol r$, define
\[
P(\hat{\boldsymbol{\theta}},\boldsymbol r)=
\begin{cases}
Q(\hat\theta^1,\boldsymbol r),
&\text{if } w(\hat\theta^k)\geq t(\hat\theta^1)
\text{ for all } k=2,\ldots,K,\\
0,&\text{otherwise},
\end{cases}
\]
and
\[
B(\hat{\boldsymbol{\theta}},\boldsymbol r)
=t(\hat\theta^1)P(\hat{\boldsymbol{\theta}},\boldsymbol r).
\]
Thus, after the initial report $z$, the allocation lottery
$Q(z)$ and the winning payment $t(z)$ are fixed, while
subsequent reports can only rule out allocation.

We first verify IC and IR at stages $2,\ldots,K$.
If allocation has already been ruled out, all subsequent
reports yield zero utility. Otherwise, if $w(\theta)<t(z)$,
truthful reporting guarantees zero utility, while continuation
can only yield nonpositive utilities. If $w(\theta)\geq t(z)$,
truthful continuation yields nonnegative utilities, and any
deviation can only replace some of them with zero.
By monotonicity, truthful reporting is optimal and
individually rational after every history.

At stage 1, anticipating truthful reporting by future selves,
a type-$\theta$ buyer who reports $z$ obtains utility
\[
\max\{0,\underline m(z)u(\theta,1,t(z))\},
\]
since truthful reporting at stage~2 rules out allocation if
$w(\theta)<t(z)$, while otherwise the binary recursion scales
the nonnegative winning utility by $\underline m(z)$.

To verify IC, using $\underline m'(z)=c\underline m(z)$
and \eqref{eq:biseparable-price}, we obtain
\[
\frac{\frac{d}{dz}[\underline m(z)u(\theta,1,t(z))]}
{c\underline m(z)}
=u(\theta,1,t(z))-u(z,1,t(z))
+u(z,1,t(z))
\left(1-\frac{u_\tau(\theta,1,t(z))}
{u_\tau(z,1,t(z))}\right).
\]
The difference $u(\theta,1,t(z))-u(z,1,t(z))$ has
the sign of $\theta-z$ and absolute value at least
$\underline{D}|\theta-z|$. Moreover,
\[
\left|1-\frac{u_\tau(\theta,1,t(z))}
{u_\tau(z,1,t(z))}\right|
\leq\frac{\overline{D}}{\underline{D}}|\theta-z|.
\]
Since $0\leq u(z,1,t(z))\leq \overline{D}/c$, the derivative
has the sign of $\theta-z$ whenever $c>(\overline{D}/\underline{D})^2$.
Thus, $\underline m(z)u(\theta,1,t(z))$ is maximized
at $z=\theta$. Since its value at $z=\theta$ is
nonnegative, stage-1 IC and IR follow.

Along the truthful path, allocation is never ruled out
by a report. Hence $q_\varepsilon(\theta)=q_\delta(\theta)$
and
\[
0\leq V_\varepsilon(\theta)
=\underline m(\theta)u(\theta,1,t(\theta))
\leq \overline{D}/c.
\]

\medskip
\noindent\textbf{Step 4: Verify the approximation bounds.}
By construction, $\|q_\varepsilon-q\|_\infty\leq\delta$
and $\|V_\varepsilon\|_\infty\leq \overline{D}/c$.
Expected revenue is
\[
R=\int_0^1 q_\delta(\theta)t(\theta)\,dF(\theta).
\]
By \eqref{eq:biseparable-price-bound},
\[
\left|R-\int_0^1 w(\theta)q(\theta)\,dF(\theta)\right|
\leq w(1)\delta+\frac{\overline{D}}{\underline{D}c}.
\]
Choosing $\delta$ sufficiently small and $c>(\overline{D}/\underline{D})^2$
sufficiently large ensures that all three approximation
errors are below $\varepsilon$.
By Step 2 and the definition of $B$, all transfers lie
in $[0,w(1))$.
\end{proof}

\subsubsection*{\RN{2}.8: Proofs for results in Section~\ref{sect:finite}}\label{oa:bounded}

To prove Proposition~\ref{prop:finiteK}, we first record the corresponding bound for the recursive value of allocation lotteries by the following lemma. For a binary distortion function $g$, write $U_g$, $\Phi_g$, and $\mathcal U^R_g$ for a fixed $U$, its representation set $\Phi$ in \eqref{eq_CRA},
and its recursive extension. The bounds hold uniformly
over all such $U$ with the same binary distortion $g$. Recall that $\eta=\sup_{p\in[0,1]}[p-g(p)]$.

\begin{lemma}\label{lemm:finiteK}
For any allocation lottery $Q$ with at most $n$ stages,
\[
\mathcal U^R_g(Q)\geq |Q|-n\eta .
\]    
\end{lemma}
\begin{proof}[Proof of Lemma~\ref{lemm:finiteK}]
We first note that, for any single-stage monetary payoff lottery $l$ supported on $[0,1]$,
\[
U_g(l)\geq \mathbb E[l]-\eta.
\]
To see this, using the distorted-probability representation,
\begin{align*}
U_g(l)
&=
\min_{\phi\in\Phi_g}\int_0^1 \phi\bigl(1-F_l(t)\bigr)\,dt \\
&\ge
\int_0^1 \min_{\phi\in\Phi_g}\phi\bigl(1-F_l(t)\bigr)\,dt  
=\int_0^1 g\bigl(1-F_l(t)\bigr)\,dt  \\
&\ge
\int_0^1 \bigl(1-F_l(t)-\eta\bigr)\,dt  
=\mathbb{E}[l]-\eta .
\end{align*}

We now prove the claim by induction on the number of stages. For $n=1$, $Q$ is a single-stage allocation lottery that pays $1$ with probability $|Q|$ and $0$ otherwise. Hence
\[
\mathcal U^R_g(Q)=g(|Q|)\geq |Q|-\eta.
\]

Suppose the claim holds for all allocation lotteries with
at most $n-1$ stages. Consider an $n$-stage allocation
lottery $Q$, and let $\mathcal U^R_g(Q\mid r^1)$ denote
its recursive continuation utility conditional on the
first-stage draw $r^1$.
By monotonicity, $\mathcal U^R_g(Q\mid r^1)\in[0,1]$.
Applying the single-stage bound and the induction hypothesis,
we obtain
\begin{align*}
\mathcal U^R_g(Q)
&\geq \mathbb E[\mathcal U^R_g(Q\mid r^1)]-\eta\\
&\geq \mathbb E[\mathbb E[Q\mid r^1]]-n\eta\\
&=|Q|-n\eta.
\end{align*}
This proves the claim.
\end{proof}

\begin{proof}[Proof of Proposition~\ref{prop:finiteK}]
Fix any incentive-compatible and individually rational
mechanism with at most $K$ stages. Let $Q(\theta)$ be the on-path  allocation lottery assigned to type $\theta$, and let $V(\theta)$ denote the buyer's truthful payoff.

By Lemma~\ref{lemm:finiteK}, applied with $n=K$, we have
\[
\mathcal U^R_g(Q(\theta))\geq |Q(\theta)|-K\eta
\]
for every $\theta$.

The necessity argument in Proposition~\ref{prop:Rimplementability}
does not use the restriction on $V(0)$. Its pairwise bounds imply that $V$ is Lipschitz and $V'(t)\geq\mathcal U^R_g(Q(t))$
almost everywhere. Integrating and using $V(0)\geq0$ gives
\[
V(\theta)\geq \int_0^\theta \mathcal U^R_g(Q(t))\,dt.
\]
For type $\theta$, the expected monetary surplus generated by the allocation is $\theta |Q(\theta)|$. Since the buyer is  risk averse, his expected monetary payoff is at least his utility $V(\theta)$. Therefore, the seller's expected revenue from type $\theta$ is bounded above by $\theta |Q(\theta)|-V(\theta)$, and total expected revenue satisfies
\[
R
\leq
\int_0^1
\left[
\theta |Q(\theta)|
-
\int_0^\theta \mathcal U^R_g(Q(t))\,dt
\right]dF(\theta).
\]
By integration by parts,
\[
R
\leq
\int_0^1
\left[
\theta |Q(\theta)|
-
\mathcal U^R_g(Q(\theta))\frac{1-F(\theta)}{f(\theta)}
\right]dF(\theta).
\]
Using $\mathcal U^R_g(Q(\theta))\geq |Q(\theta)|-K\eta$, we obtain
\[
\begin{aligned}
R
&\leq
\int_0^1
|Q(\theta)|
\left[
\theta-\frac{1-F(\theta)}{f(\theta)}
\right]
dF(\theta)
+
K\eta
\int_0^1\frac{1-F(\theta)}{f(\theta)}\,dF(\theta)\\
&=
\int_0^1
|Q(\theta)|
\left[
\theta-\frac{1-F(\theta)}{f(\theta)}
\right]
dF(\theta)
+
K\eta
\int_0^1(1-F(\theta))\,d\theta\\
&\leq
\int_0^1
\left[
\theta-\frac{1-F(\theta)}{f(\theta)}
\right]^+
dF(\theta)
+
K\eta.
\end{aligned}
\]
The last inequality uses $|Q(\theta)|\in[0,1]$ and $\int_0^1(1-F(\theta))\,d\theta\leq1$.

Since the mechanism was arbitrary, taking the supremum over all IC and IR mechanisms with at most $K$ stages yields the desired bound.
\end{proof}

\medskip

For the convergence claim as $\eta$ approaches $0$ in Section~\ref{sect:finite}, no
regularity is needed. By cash invariance and
Lemma~\ref{lemm:finiteK} applied to $1-Q(\theta)$,
$\overline m(\theta)=1-\mathcal U^R_g(1-Q(\theta))
\leq |Q(\theta)|+K\eta$. Thus the pairwise bounds imply
that the menu with allocation $|Q(\theta)|$ and payment
$\theta|Q(\theta)|-V(\theta)$ is $K\eta$-approximately IC
for a risk-neutral buyer. It is IR and earns at least $R$.
The discount argument in the proof of
Proposition~\ref{prop:finiteK-MS} below therefore bounds $R$
by optimal risk-neutral revenue plus $2\sqrt{K\eta}$.
Conversely, any posted price remains feasible.

We now show that a similar revenue bound holds for multi-self
agents. In the following proposition, we assume that, for each type, monetary payoffs
under all reporting strategies lie in an interval of length
at most one. This restriction is natural in many standard
selling mechanisms. Under ex-post IR after every history
and no subsidies from the seller to the buyer, the buyer
pays at most his reported value upon allocation and
nothing otherwise. Hence, the realized monetary payoff
of a type-$\theta$ buyer lies in $[\theta-1,\theta]$,
even under misreporting.

Without this restriction, payoffs lie in $Z$, of length
$D=1+2\bar\tau$. Applying \eqref{eq:MS-mean-bound} below
to payoffs normalized to $(x+\bar\tau)/D$ and rescaling
replaces $\eta$ by $D\eta$ throughout the proof, giving
the error bound $2\sqrt{KD\eta}$.

\begin{proposition}
\label{prop:finiteK-MS}
Suppose $U$ exhibits risk-averse CRA and $\mathcal U=\mathcal U^M$ extends $U$. Fix any finite $K<\infty$. Under the above payoff-range restriction, the seller's maximal expected revenue among IC and IR mechanisms with at most $K$ stages satisfies
\[
R_K(g)
\leq
\int_0^1
\left[
\theta-\frac{1-F(\theta)}{f(\theta)}
\right]^+
dF(\theta)
+2\sqrt{K\eta}.
\]
\end{proposition}

\begin{proof}[Proof of Proposition~\ref{prop:finiteK-MS}]
We first prove the claim for $K=2$. 

Fix any two-stage IC and IR direct mechanism $(P,B)$
satisfying the payoff restriction. Write $|P(\cdot)|$ and
$|B(\cdot)|$ for the reduced allocation probability and expected transfer, respectively, under the indicated reports. Let $V(\theta)$ denote the first-stage self's truthful utility, and let
$V(\theta\mid h^1)$ denote the second-stage self's truthful continuation utility conditional on history $h^1$.

By cash invariance and the single-stage bound established
in the proof of Lemma~\ref{lemm:finiteK}, every single-stage
monetary-payoff lottery $l$ supported on an interval of
length at most one satisfies
\begin{equation}\label{eq:MS-mean-bound}
\mathbb E[l]-\eta\leq U(l)\leq\mathbb E[l].
\end{equation}
Thus, an exact utility comparison under $U$ implies an expected-payoff comparison with an error of at most $\eta$.

Fix types $\theta$ and $\theta'$. Suppose the first-stage self of type $\theta$ reports $\theta'$. After any realization $r^1$, his second-stage self reaches history $(\theta',r^1)$. Exact second-stage incentive compatibility implies
\[
\begin{aligned}
V(\theta\mid(\theta',r^1))
&=
U\!\left(
\theta P(\theta',\theta\mid r^1)
-
B(\theta',\theta\mid r^1)
\right)\\
&\geq
U\!\left(
\theta P(\theta',\theta'\mid r^1)
-
B(\theta',\theta'\mid r^1)
\right).
\end{aligned}
\]
Applying \eqref{eq:MS-mean-bound} and averaging over $r^1$ gives
\begin{equation}\label{eq:MS-stage2}
\theta|P(\theta',\theta)|-|B(\theta',\theta)|
\geq
\theta|P(\theta',\theta')|-|B(\theta',\theta')|-\eta.
\end{equation}

First-stage incentive compatibility gives
\[
V(\theta)
\geq
U\!\left(
\theta P(\theta',\theta)-B(\theta',\theta)
\right).
\]
Applying \eqref{eq:MS-mean-bound} once more yields
\begin{equation}\label{eq:MS-stage1}
\theta|P(\theta,\theta)|-|B(\theta,\theta)|
\geq
\theta|P(\theta',\theta)|-|B(\theta',\theta)|-\eta.
\end{equation}
Combining \eqref{eq:MS-stage2} and \eqref{eq:MS-stage1}, we obtain
\begin{equation}\label{eq:MS-approxIC}
\theta|P(\theta,\theta)|-|B(\theta,\theta)|
\geq
\theta|P(\theta',\theta')|-|B(\theta',\theta')|-2\eta
\end{equation}
for every $\theta,\theta'$. Thus, the reduced allocation-transfer menu is approximately incentive compatible for a risk-neutral buyer, with error $2\eta$.

Individual rationality and \eqref{eq:MS-mean-bound} imply
\[
\theta|P(\theta,\theta)|-|B(\theta,\theta)|\geq0,
\]
and therefore
\begin{equation}\label{eq:MS-transfer-bound}
|B(\theta,\theta)|
\leq
\theta|P(\theta,\theta)|
\leq1.
\end{equation}

If $\eta=0$, the reduced menu is already incentive compatible
for a risk-neutral buyer. If $2\eta\geq1$, the revenue bound
holds trivially since $R\leq1$. We therefore assume
$0<2\eta<1$.

Now construct an auxiliary one-stage menu associated
with the original mechanism $(P,B)$. For every $\hat\theta\in\Theta$, this menu contains the option
\[
\left(
|P(\hat{\theta},\hat{\theta})|,\,
\bigl(1-\sqrt{2\eta}\bigr)|B(\hat{\theta},\hat{\theta})|
\right),
\]
which allocates the good with probability $|P(\hat{\theta},\hat{\theta})|$ and charges expected transfer $\bigl(1-\sqrt{2\eta}\bigr)|B(\hat{\theta},\hat{\theta})|$. The menu also includes the outside option, with allocation and transfer both equal to zero.

Take the closure of this menu, which is compact by boundedness
of allocation probabilities and transfers. Let
$(\tilde q(\theta),(1-\sqrt{2\eta})\tilde b(\theta))$
denote a utility-maximizing option for a risk-neutral type
$\theta$, chosen measurably. Define a one-stage direct
mechanism that assigns this option to report $\theta$.
The resulting one-stage direct mechanism is exactly incentive compatible, because each type receives his preferred option from the menu, and individually rational because the outside option is available.

Since the original option indexed by $\theta$ remains available, optimality of the selected option implies
\begin{equation}\label{eq:MS-menu-choice}
\begin{aligned}
&\theta\tilde q(\theta)
-
\bigl(1-\sqrt{2\eta}\bigr)
\tilde b(\theta)\\
&\qquad\geq
\theta|P(\theta,\theta)|
-
\bigl(1-\sqrt{2\eta}\bigr)|B(\theta,\theta)|.
\end{aligned}
\end{equation}
By individual rationality, \eqref{eq:MS-approxIC} also holds
against the outside option, and by continuity it extends
to the closure of the original menu. Applying \eqref{eq:MS-approxIC} to the option $(\tilde q(\theta),\tilde b(\theta))$ gives
\begin{equation}\label{eq:MS-original-choice}
\theta|P(\theta,\theta)|-|B(\theta,\theta)|
\geq
\theta\tilde q(\theta)
-\tilde b(\theta)-2\eta.
\end{equation}
Combining \eqref{eq:MS-menu-choice} and \eqref{eq:MS-original-choice} yields
\[
\tilde b(\theta)
\geq
|B(\theta,\theta)|-\sqrt{2\eta}.
\]
Hence, using \eqref{eq:MS-transfer-bound},
\[
\begin{aligned}
&\bigl(1-\sqrt{2\eta}\bigr)
\tilde b(\theta)\\
&\qquad\geq
\bigl(1-\sqrt{2\eta}\bigr)
\left(
|B(\theta,\theta)|-\sqrt{2\eta}
\right)\\
&\qquad\geq
|B(\theta,\theta)|-2\sqrt{2\eta}.
\end{aligned}
\]
The auxiliary one-stage mechanism therefore earns expected revenue at least
\[
R-2\sqrt{2\eta}.
\]
By the standard one-stage envelope bound, the expected revenue of the auxiliary one-stage mechanism is at most
\[
\int_0^1
\left[
\theta-\frac{1-F(\theta)}{f(\theta)}
\right]^+
dF(\theta).
\]
Consequently,
\[
R
\leq
\int_0^1
\left[
\theta-\frac{1-F(\theta)}{f(\theta)}
\right]^+
dF(\theta)
+
2\sqrt{2\eta}.
\]
Taking the supremum over all such two-stage direct mechanisms proves the result.

The extension to arbitrary finite $K>2$ is by the same backward-induction argument. At the last stage, the continuation problem is single-stage, so converting the exact utility comparison into an expected-payoff comparison loses at most $\eta$. Moving one stage earlier adds at most one further $\eta$:
conditional on histories with all previous reports equal
to $\theta'$, we compare reporting $\theta$ with reporting
$\theta'$, followed in either case by truthful reporting
at all subsequent stages. By reduction of compound lotteries,
the current self's exact incentive constraint again implies
the corresponding expected-payoff inequality with an error
of at most $\eta$. Iterating this argument back to the first stage shows that the reduced allocation-transfer menu induced by any $K$-stage MS mechanism is $K\eta$-approximately incentive compatible for a risk-neutral buyer. If $\eta=0$ or $K\eta\geq1$, the bound follows by the same
reasoning as in the two-stage case. Otherwise, the auxiliary one-stage menu construction above can then be applied with  multiplier $1-\sqrt{K\eta}$ on the expected transfer. Its revenue is at least $R-2\sqrt{K\eta}$, while the standard one-stage envelope bound implies that its revenue is no larger than the risk-neutral monopoly benchmark. Hence
\[
R_K(g)
\leq
\int_0^1
\left[
\theta-\frac{1-F(\theta)}{f(\theta)}
\right]^+
dF(\theta)
+
2\sqrt{K\eta}.
\]
\end{proof}

\subsubsection*{\RN{2}.9: Proofs for results in Section~\ref{sect:length}}\label{oa:stopgo}
\begin{proof}[Proof for Proposition~\ref{prop:binary-path-bound}]
Let $Q$ be a $K$-stage stop-or-go  allocation lottery with continuation probabilities $(q_1,\ldots,q_K)$ and reduced allocation probability $p$. Then $\prod_{k=1}^K q_k=p$. Since each $q_k\leq 1$, we must have $q_k\geq p$ for every $k$; otherwise the product would be strictly below $p$.

By definition of $\beta_p$, for every $x\in[p,1)$ we have $\frac{\log g(x)}{\log x}\leq \beta_p$. Since $\log x<0$ on $(0,1)$, this implies $\log g(x)\geq \beta_p\log x$, or equivalently $g(x)\geq x^{\beta_p}$. The same inequality holds at $x=1$ because $g(1)=1$.

Note that the recursive utility of the stop-or-go allocation lottery $Q$ is
\[
\mathcal U^R(Q)
=
\prod_{k=1}^K g(q_k)
\geq
\prod_{k=1}^K q_k^{\beta_p}
=
\left(\prod_{k=1}^K q_k\right)^{\beta_p}
=
p^{\beta_p}.
\]
Since $p\in(0,1)$ and $\beta_p<\infty$, the lower bound is strictly positive and independent of $K$.
\end{proof}

For the revenue implication, suppose $\beta_{1/2}<\infty$.
For each $\theta$, either $|Q(\theta)|<1/2$, generating
an efficiency loss of at least $\theta/2$, or
$\mathcal U^R(Q(\theta))\geq 2^{-\beta_{1/2}}$.
The revenue bound obtained by integration by parts in the
proof of Proposition~\ref{prop:finiteK} therefore gives
\[
\int_0^1 \theta\,dF(\theta)-R
\geq
\int_0^1
\min\left\{
\frac{\theta}{2},
2^{-\beta_{1/2}}
\frac{1-F(\theta)}{f(\theta)}
\right\}dF(\theta)
>0.
\]
The lower bound is independent of the allocation rule
and the number of stages.

 \setstretch{1.1}
 \bibliographystyleAppendix{ecta}
\bibliographyAppendix{references-online}

\end{document}